\pdfoutput=1

\documentclass[english,11pt]{article}

\input{macros}

\begin{document}

\title{Spatiotemporal Crash Prediction for Autonomous Vehicle Deployment: A Case Study in San Francisco}

\author[1]{Chengpiao Huang}
\author[1]{Nathan Weill}
\author[2]{Bowen Fang}
\author[1,3,*]{Kaizheng Wang}
\author[2,3]{Xuan Di}
\affil[1]{Department of Industrial Engineering and Operations Research, Columbia University, New York, United States}
\affil[2]{Department of Civil Engineering and Engineering Mechanics, Columbia University, New York, United States}
\affil[3]{Data Science Institute, Columbia University, New York, United States}
\affil[*]{kaizheng.wang@columbia.edu}

\date{\today}

\maketitle
% Keep main-text sections out of the table of contents (it lists the appendix only).
\addtocontents{toc}{\protect\setcounter{tocdepth}{-1}}

\begin{abstract}
Autonomous vehicle (AV) crash records remain sparse, making it challenging to predict the spatial distribution of AV crashes across urban areas. We develop a predictive framework that leverages the more extensive human-driven vehicle (HV) crash records to estimate AV crash counts at the zone level. It jointly models HV and AV crash counts using Poisson distributions with a shared zone- and time-dependent baseline, scaled by their respective fleet mileages. A covariate-dependent multiplier captures spatial variation in the relationship between AV and HV crashes. By profiling out the shared baseline, we reduce parameter estimation to a convex optimization problem. We evaluate the model on crashes reported under California's autonomous testing permits across 65 zones in San Francisco using temporal holdouts and geospatial splits, the latter serving as a proxy for cross-city transfer to regions with no observed AV crashes. The model achieves consistent predictive performance in ranking zones by AV crash counts, while absolute-count accuracy varies across years and spatial configurations. HV crash records provide substantial predictive information, with additional geographic covariates improving performance in some settings. Given the limited availability of fine-grained vehicle exposure data, we focus on predicting AV crash counts rather than estimating the relative per-mile crash risk of AVs and HVs.
\end{abstract}
\noindent{\bf Keywords:} Autonomous vehicles, crash prediction, Poisson model, traffic safety

\section{Introduction}\label{sec-intro}

Autonomous vehicles (AVs) are transitioning from controlled testing to large-scale commercial deployment in several major U.S.\ cities. In California, companies including Waymo and Cruise have logged millions of autonomous miles \citep{CADMVAVdisengagement}. As deployment expands, understanding where AV crashes are likely to occur is increasingly important for policymakers and operators. In this paper, we develop a framework for predicting AV crash counts across urban zones to inform safety assessment and deployment planning.

\begin{figure}[H]
    \centering
    \subcaptionbox{AV crashes in autonomous mode ($276$)}{\includegraphics[width=0.45\linewidth]{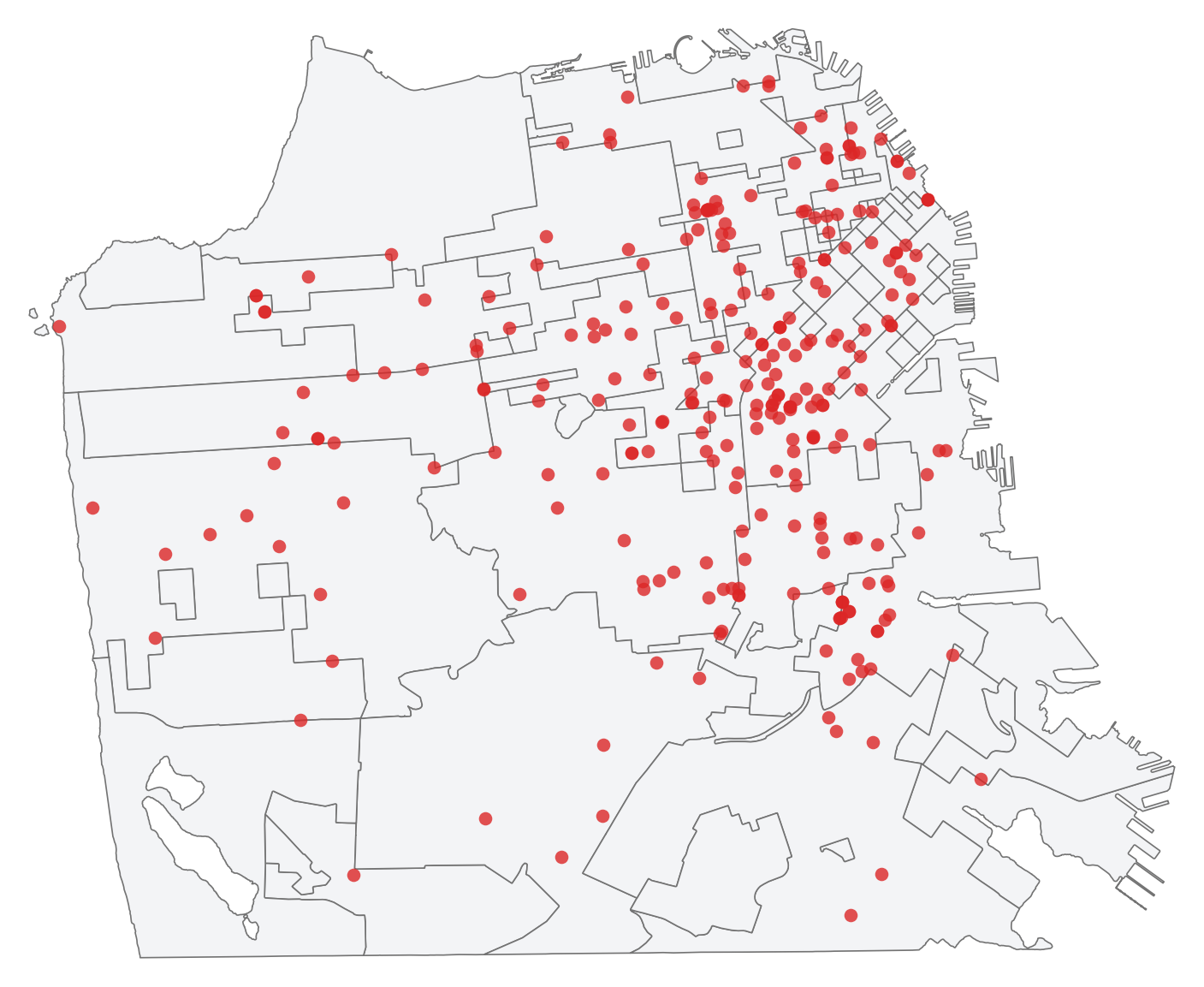}}
    \qquad
    \subcaptionbox{HV injury crashes ($15{,}717$)}{\includegraphics[width=0.45\linewidth]{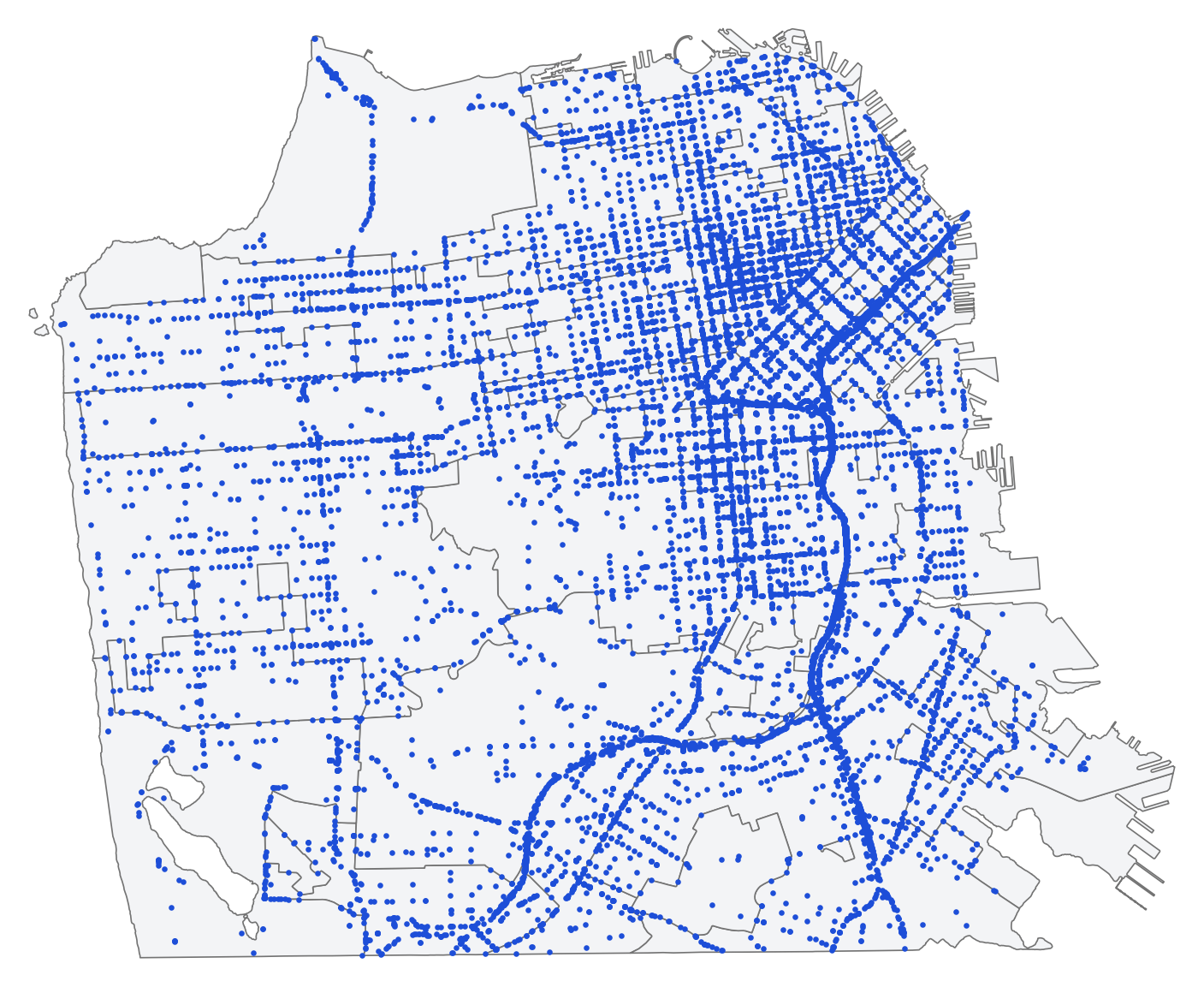}}
    \caption{AV (left) and HV (right) crashes in San Francisco, 2021--2025. Lines show the superzone boundaries of \Cref{sec-data}.}
    \label{fig: SF accident maps}
\end{figure}

A central challenge is the scarcity of AV crash observations relative to vehicle mileage. For example, only tens of AV crashes are reported annually in San Francisco under California's autonomous testing permits \citep{CADMVAVcollision}. To address this challenge, we leverage the much larger crash record of human-driven vehicles (HVs), which captures road and traffic conditions that may also influence AV crashes. As illustrated in \Cref{fig: SF accident maps}, HV crash patterns provide a useful starting point for predicting AV crashes. However, differences in driving behavior and operational exposure mean that AV and HV crash patterns need not coincide.

We develop a spatially and temporally heterogeneous Poisson framework that jointly models AV and HV crash counts. Their expected counts share a zone- and year-specific baseline, scaled by annual fleet mileage, while the AV mean includes a covariate-dependent multiplier:
\begin{align*}
    \text{Expected HV crashes} &= \text{HV fleet mileage} \times \text{shared baseline},\\[4pt]
    \text{Expected AV crashes} &= \text{AV fleet mileage} \times \text{shared baseline} \times \text{AV-to-HV multiplier}.
\end{align*}

Rather than modeling AV and HV crash patterns independently, we focus on their relationship: although each may be complex, their systematic differences may follow a simpler structure captured by zone characteristics. We allow the shared baseline to vary freely across zones and years, accounting for spatial and temporal heterogeneity. By eliminating this baseline through profile likelihood, we obtain a convex optimization problem whose dimension depends only on the number of covariates.

Our approach is intended for settings where HV crashes are recorded but AV crash records are scarce or absent: given where crashes currently occur, it predicts where AV crashes should be expected. We evaluate it using San Francisco crash data from autonomous testing, the part of AV operations for which both crashes and mileage are reported consistently, through temporal and spatial holdout experiments. Spatial holdouts, which predict AV crashes in areas without AV training observations, correspond most closely to this intended use and serve as a proxy for cross-city transfer; temporal holdouts check prediction in later years within the same areas. We benchmark the model against an intercept-only joint model, whose predictions are proportional to each zone's HV crash count, and a previous-year AV baseline. Given the scarcity of AV crash observations, we also develop a structured uncertainty quantification pipeline combining random-weighting bootstrap and parametric Poisson simulation.

Our contributions are both methodological and empirical. Methodologically, we propose a joint Poisson model that leverages extensive HV crash records to predict the spatial distribution of AV crashes from limited AV observations. We pair the model with bootstrap procedures that separate the uncertainty of the expected crash counts, of the realized counts, and of the evaluation metrics, an important distinction when AV crashes are this sparse. Empirically, we find that the HV crash record carries most of the information about where AV crashes occur: ranking zones by their HV crash counts alone performs nearly as well as the model with selected zone characteristics, whose contribution is small and inconsistent. The predictions rank zones consistently across test years and in parts of the city withheld from fitting, whereas the predicted totals depend on year-to-year changes in the ratio of AV to HV crash rates and on the estimated AV mileage.

\begin{comment}
We evaluate predictions using San Francisco data in temporal holdouts, which predict later years from earlier observations, and spatial holdouts, which fit the AV component in one part of the city and test it in another. We compare the full model with an intercept-only joint model and a previous-year AV baseline, and use separate uncertainty analyses for fitted means, simulated crash counts, and performance metrics. The spatial holdouts test extrapolation to areas without AV training labels within San Francisco; they do not establish accuracy in a different city.

Our methodological contribution is a parsimonious way to combine sparse AV crash records with abundant HV observations while avoiding the estimation of a separate baseline parameter for each zone-year. Empirically, we assess how much prediction improves beyond the shared HV baseline when zone characteristics enter the relative-count model.
\end{comment}

\begin{comment}
\begin{figure}[H]
    \centering
    \subcaptionbox{AV Accidents in SF from 2020 to 2023}{\includegraphics[width=0.4\linewidth]{figures/AV_2020_2023.png}}
    \qquad
    \subcaptionbox{HV Accidents in SF from 2020 to 2023}{\includegraphics[width=0.4\linewidth]{figures/HV_2020_2023.png}}
    \caption{AV (left) and HV (right) crashes in San Francisco from 2020 to 2023.}
    \label{fig: SF accident maps}
\end{figure}
\end{comment}

The rest of the paper is organized as follows. \Cref{sec-litreview} reviews the related works. \Cref{sec-model} presents the joint Poisson model and its estimation and prediction procedures. \Cref{sec-data} describes the data sources and spatial aggregation. \Cref{sec-experiment-design} presents the experimental design and evaluation procedures. \Cref{sec-results} reports experimental results. \Cref{sec-discussions} discusses limitations and future directions. \Cref{sec-conclusion} concludes the paper.

\section{Literature review}\label{sec-litreview}

Existing work relevant to our problem includes comparisons of AV and human-driver safety, statistical models for crash counts, and spatial models of crash risk. AV safety studies have primarily focused on aggregate comparisons between fleets, whereas the crash-modeling literature has examined variation across road segments or geographic zones. Our setting combines these two problems: predicting spatial variation in AV crash counts when AV observations are sparse.

\subsection{Benchmarking AV safety against human drivers}\label{sec-lit-benchmark}

A growing body of retrospective work compares AV crash rates against human references. \citeauth{Kusano et al.}{Kusano2024} analyze Waymo's rider-only fleet over 7.1 million miles and report substantially lower injury-crash rates than matched human benchmarks, with follow-up work extending the comparison to 56.7 million miles and disaggregating by crash type \citep{DiLillo2024}. Most closely related to our approach, \citeauth{Abdel-Aty and Ding}{AbdelAtyDing2024} conduct a matched case-control analysis of AV and human-driven crashes in California, finding that automated driving systems are generally involved in fewer crashes than human drivers but fare worse under specific conditions such as dawn/dusk and turning maneuvers. These studies use human-driven vehicles as a reference for AV safety, but focus primarily on aggregate crash rates rather than prediction of spatial variation within a city.

Because observed AV crashes remain sparse---demonstrating AV safety from crash counts alone would require hundreds of millions of driven miles \citep{KalraPaddock2016}---several studies use alternative safety outcomes or simulation. One is to abandon crashes as the unit of analysis: \citeauth{Ding et al.}{Ding2024conflicts} derive surrogate safety thresholds from traffic-flow dynamics precisely because crash data are unavailable at the resolution required, and \citeauth{He et al.}{He2025mixed} evaluate mixed AV and human traffic at freeway merges through driving-behavior simulation. Another is to work intensively with the few crashes that exist: \citeauth{Li et al.}{Li2024cutin} generalize a small set of recorded cut-in collisions into a large library of test scenarios, and \citeauth{Stockem Novo et al.}{StockemNovo2023} evaluate automated vehicles from onboard physics and motion prediction rather than from crash outcomes at all. We instead retain observed crashes as the outcome and use the larger HV crash record to supplement the limited AV data.

\subsection{Count regression for crash data}\label{sec-lit-count}

Poisson and negative-binomial regression have long been used to relate crash counts to roadway and traffic characteristics \citep{Miaou1994,LordWashingtonIvan2005}. Extensions include zero-inflated, random-parameter, and finite-mixture models for excess zeros and unobserved heterogeneity \citep{LordMannering2010}. More recent studies have also used tree-based \citep{Iranmanesh2022} and neural-network models \citep{Allahem2025, Almutairi2025} for crash prediction and risk classification.

Our model instead jointly models HV and AV crash counts, using a shared zone-year baseline that is eliminated by profile likelihood. The resulting model estimates a covariate-dependent AV-to-HV multiplier for predicting AV crash counts, rather than the relative per-mile crash risk of the two fleets.

%The problem of ranking units by risk, rather than predicting each unit's count exactly, connects our evaluation to \citeauth{Iranmanesh et al.}{Iranmanesh2022}, whose object is likewise the identification of high-risk segments. Our results in \Cref{sec-results} suggest that this ranking view is the more robust one under severe data scarcity.

\subsection{Spatial structure in crash risk}\label{sec-lit-spatial}

Because crashes are inherently georeferenced, a substantial literature models their spatial structure. Zonal approaches aggregate crashes to areal units such as traffic analysis zones and relate them to macroscopic covariates, typically via Bayesian hierarchical models with conditional autoregressive priors that capture correlation among adjacent zones \citep{Quddus2008}, while grappling with the modifiable areal unit problem (MAUP) and the choice of spatial scale \citep{Ziakopoulos2020}. A complementary line treats crashes as a point pattern and models the underlying intensity directly through log-Gaussian Cox processes \citep{Diggle2013, Gilardi2022}, increasingly on the road network itself rather than in the plane, where kernel convolutions over shortest-path distances can propagate latent risk across connected segments \citep{Wu2026}.
We do not impose a spatial prior across neighboring zones. Instead, the model borrows information from HV crashes observed within the same zone. We evaluate spatial generalization by withholding a contiguous region from AV model fitting.

\section{Model formulation}\label{sec-model}

We specify the joint crash-count model, derive its profile-likelihood estimator, and describe how it generates AV crash-count predictions.

% Our framework rests on a single structural idea: autonomous and human-driven vehicles travelling the same streets in the same year are exposed to the same ambient risk. If that ambient risk can be read off the abundant human-driven crash record, then the scarce AV record is left with a much smaller job---identifying only how AV risk \emph{departs} from it. This section makes the idea precise, shows that the resulting estimation problem is convex, and sets out how we select features and evaluate predictions.

% Throughout we assume the study region has been divided into $K$ contiguous zones, indexed by $i$, and that each zone-year carries a vector of observable characteristics $x(i,t)$. \Cref{sec-data} describes how the zones are formed and the features constructed for San Francisco; nothing in this section depends on those particulars.

\subsection{Joint Poisson model}\label{sec-joint-poisson}

We assume that the region of interest (e.g., a city) is divided into $K$ zones. For zone $i=1,...,K$, in year $t$, we let $n_H(i,t)$ and $n_A(i,t)$ denote the corresponding HV and AV crash counts, respectively, and let $x(i,t)$ denote a vector of zone characteristics. In \Cref{sec-data}, we describe how the zones are formed and the features constructed for San Francisco. We use $N_H(t)$ and $N_A(t)$ to denote the annual HV and AV fleet mileages, respectively.

% We model the two fleets as sharing a common, unobserved risk surface and differing by a multiplicative factor that depends on where they drive.

% We index zones by $i$ and years by $t$. Each observation is $\big(x(i,t), \, n_H(i,t), \, n_A(i,t)\big)$, where $x(i,t)$ is the zone feature vector, $n_H(i,t)$ and $n_A(i,t)$ are HV and AV crash counts, and $N_H(t)$, $N_A(t)$ denote citywide HV and AV mileage in year $t$. 
We model the HV and AV crash counts in zone $i$ and year $t$ as independent Poisson random variables:
\begin{align}
& n_H(i,t) \sim \Pois \big(\lambda(i,t) \cdot N_H(t)\big), \label{eqn-hv-model} \\
& n_A(i,t) \sim \Pois \big( \lambda(i,t) \cdot N_A(t) \cdot r(i,t)\big),
\label{eqn-av-model}
\end{align}
with
\begin{equation}
    r(i,t) = e^{\beta^\top x(i,t)}.
\end{equation}
Here, $\lambda(i,t)\ge 0$ is an unknown \emph{risk baseline} shared by HV and AV fleets: it measures the crash intensity of zone $i$ in year $t$ per citywide vehicle mile. The term $r(i,t) = e^{\beta^\top x(i,t)}$ is an \emph{AV-to-HV multiplier} that captures how the expected AV crash count departs from the shared baseline. The coefficient vector $\beta$ is shared across zones and years. Normalizing by fleet mileage $N_H(t)$ and $N_A(t)$ allows the coefficient vector $\beta$ to transfer across cities and years with differing deployment scales.

We allow the baseline $\lambda(i,t)$ to vary freely across zones and years to account for spatial and temporal heterogeneity. Rather than specify separate models for AV and HV crash risks, we model their relative difference through the AV-to-HV multiplier $r(i,t) = e^{\beta^\top x(i,t)}$. Our main modeling premise is that each fleet's risk may follow a complex pattern, but their relative difference may follow a simpler relationship with the zone characteristics $x(i,t)$. We therefore use a common coefficient vector $\beta$ across zones and years, while leaving the baseline $\lambda(i,t)$ unrestricted.

\subsection{Estimation of the AV-to-HV risk ratio}\label{sec-estimation}

We estimate the coefficients $\beta$ of the multiplier $r(i,t)=e^{\beta^\top x(i,t)}$. Suppose we have training data for a set $\cD$ of zone-year pairs $(i,t)$. Each $(i,t)\in\cD$ corresponds to a data point $\big( n_H(i,t), n_A(i,t), x(i,t), N_H(t), N_A(t) \big)$, which consists of the HV and AV crash counts, zone characteristics, and the annual HV and AV fleet mileages.

A natural approach to estimate $\beta$ is through maximum likelihood. Denote the Poisson negative log-likelihood (NLL), for $\Pois(\theta)$ with sample $z$, by
\[
\ell(\theta,z) = -\log\left( e^{-\theta}\frac{\theta^z}{z!} \right) = \theta - z\log\theta + c,
\]
where $c = \log(z!)$ is a constant independent of $\theta$. Then, the negative log-likelihood function for jointly estimating the HV and AV Poisson models over the dataset $\cD$ is given by
\[
L_0(\beta,\lambda) = 
\sum_{(i,t)\in\cD} \Big[ \underbrace{\ell\Big( \lambda(i,t) \cdot N_H(t) \, , ~ n_H(i,t) \Big)}_{\text{likelihood for HV Poisson model}} +  \underbrace{\ell\Big( \lambda(i,t) \cdot N_A(t) \cdot e^{\beta^\top x(i,t)} \, , ~ n_A(i,t) \Big)}_{\text{likelihood for AV Poisson model}}\Big].
\]
However, $L_0$ also depends on the unknown baseline $\lambda(i,t)$, which is allowed to vary freely across zones and years. We use the \emph{profile likelihood} method \citep{BCo94} to remove these baseline parameters. For each fixed $\beta$, we find the baseline values $\lambda(i,t)$ that minimize $L_0(\beta,\lambda)$, and substitute them into $L_0(\beta,\lambda)$ to obtain an objective depending only on $\beta$:
\[
L(\beta) = \min_{\lambda} L_0(\beta,\lambda).
\]
Minimizing the resulting profile objective gives the coefficient estimate. The following proposition establishes convexity; its proof appears in \suppref{sec-appendix-profile-proof}.

\begin{prop}\label{lem-profile-likelihood}
There exists a constant $C$ independent of $\beta$ such that $L(\beta) = C + \widetilde{L}(\beta)$, where
\begin{equation}\label{eqn-profile-likelihood-simplified}
    \widetilde{L}(\beta) = \sum_{(i,t)\in\cD}\left[ \left(n_A(i,t) + n_H(i,t)\right) \cdot \log\left( N_H(t) + N_A(t)\cdot e^{\beta^\top x(i,t)} \right) - n_A(i,t) \cdot \beta^\top x(i,t) \right].
\end{equation}
Moreover, $\widetilde{L}(\beta)$ is a convex function of $\beta$.
\end{prop}

The profile likelihood function $\widetilde{L}(\beta)$ depends only on $\beta$. In contrast, directly optimizing $L_0(\beta,\lambda)$ would also involve optimizing over the baseline parameter $\lambda(i,t)$ for every zone-year $(i,t)$, which can significantly increase the size of the optimization problem. Profile likelihood reduces estimation to a smaller, convex optimization problem involving only $\beta$, while retaining a flexible baseline that accounts for spatial and temporal heterogeneity. This simplifies computation and improves numerical efficiency.

The profiled objective has a simple interpretation. Conditional on the total number of crashes $n_A(i,t)+n_H(i,t)$ in a zone-year, the AV count is binomial with success probability $p(i,t)$ satisfying $\operatorname{logit} p(i,t) = \log\big(N_A(t)/N_H(t)\big) + \beta^\top x(i,t)$ \citep{Agresti2013}, and $\widetilde L(\beta)$ is the corresponding negative log-likelihood. Estimating $\beta$ is therefore a logistic regression for the share of a zone's crashes that involve an AV: any factor that affects both fleets equally cancels from this share, so only the differences between AV and HV crashes need to be modeled.

\subsection{Prediction of AV crash counts}\label{sec-prediction}

Suppose we have fitted the coefficients $\widehat{\beta}$. We now wish to predict the AV crash count for a new zone-year pair $(i,t)$. Given the zone characteristics $x(i,t)$ and AV fleet mileage $N_A(t)$, if we have a baseline estimate $\widehat{\lambda}(i,t)$, then we can predict the AV crash count as following the distribution
\[
\widehat{n}_A(i,t)
\sim
\Pois\left(\widehat{\lambda}(i,t) \cdot N_A(t) \cdot
e^{\widehat{\beta}^\top x(i,t)}\right).
\]
For a point prediction, we may report the expected value $\widehat{\lambda}(i,t) \cdot N_A(t) \cdot
e^{\widehat{\beta}^\top x(i,t)}$.

To obtain a baseline estimate $\widehat{\lambda}(i,t)$, we make use of HV crash records for the prediction year $t$. Under the HV crash count model \eqref{eqn-hv-model}, the expected HV crash count is $N_H(t)\lambda(i,t)$, and the maximum likelihood estimate of the baseline is
\[
\widehat{\lambda}(i,t) = \frac{n_H(i,t)}{N_H(t)}.
\] 

Using the HV crashes of the prediction year is not a strong restriction for forecasting: the spatial pattern of HV crashes is stable from year to year, so past HV records can stand in when current ones are not yet available.

\begin{comment}
When prediction-year HV records are unavailable, we use a pooled historical estimator
\[
\widehat{\lambda}(i,t) = 
\frac{\sum_{s<t}n_H(i,s)}{\sum_{s<t}N_H(s)},
\]
where the sums include earlier years with available HV records.
This approach combines past HV crashes and mileage to estimate the baseline for the prediction year $t$.
\end{comment}

\section{Data and spatial design}\label{sec-data}

We construct a panel of 65 San Francisco superzones observed annually from 2021 to 2025 (325 zone-years). Each observation contains HV and AV crash counts, and zone characteristics derived from crash records, land use, the road network, and ride-hailing demand, while fleet-mileage terms enter the model as citywide annual totals.

We begin with San Francisco's $981$ transportation analysis zones (TAZs) and aggregate them into contiguous superzones to reduce sparsity in AV crash counts. All spatial operations use the EPSG:26910 coordinate reference system, and crashes are assigned to zones using their geocoded coordinates.

\subsection{Data sources}\label{sec-data-sources}

Below we describe the data sources for our responses and features. A complete list of constructed features can be found in \suppref{sec-appendix-data}.

\paragraph{Crash and exposure data.}
AV crash records come from the collision reports (form OL 316) that holders of DMV testing permits must file for every collision \citep{CADMVAVcollision,CADMVAVsheet}. We extracted the date, driving mode and location of each San Francisco report from the PDF reports and geocoded the reported locations; reports whose location could not be geocoded are excluded. Only crashes in autonomous mode are included, with safety-driver-controlled incidents excluded. The panel starts in 2021. San Francisco HV fleet mileage is available only from 2020 onward, and 2020 itself is not representative: during the pandemic, only $12$ AV crashes in autonomous mode were reported in San Francisco, against $38$ to $80$ per year in 2021--2025, and the number of HV crashes was at least $15\%$ lower than in any other year between 2014 and 2025. 
%A sensitivity check that added 2020 to the training data, with the $30$ AV crashes of 2019 merged into it, did not improve the test performance and increased the overprediction of the total number of AV crashes in the temporal holdouts. 
HV crash records (2014--2025) are police-reported crashes collected by the California Highway Patrol \citep{CHPCCRS} and geocoded and distributed by the Transportation Injury Mapping System (TIMS) at UC Berkeley \citep{TIMS}; crashes without a geocoded location are excluded. Both records give the date and location of each crash. The two records differ in scope. TIMS contains only police-reported crashes in which someone was injured or killed; crashes with property damage only are not included, so every HV crash in our data has a severity between complaint of pain and fatal. AV operators, by contrast, must report every collision in autonomous mode, whatever its severity, including low-speed contacts without injury. This difference scales the AV counts relative to the HV counts and is absorbed by the intercept of the AV-to-HV multiplier (\Cref{sec-model}); it does not change which zones the model ranks as riskier, as long as the share of minor collisions among AV crashes does not vary systematically across zones. For the same reason, the estimated AV-to-HV multiplier, and the ratio of AV and HV crash rates per vehicle mile reported below, cannot be read as AVs being more dangerous than human drivers. Comparing the safety of the two fleets is outside the scope of this paper, which predicts where reported AV crashes occur. Annual HV fleet mileage in San Francisco (2020--2025) is obtained from the SFCTA congestion dashboard \citep{HVMT}.

\paragraph{Scope of the AV data: autonomous testing.} The AV crash counts and the AV mileage $N_A(t)$ both describe autonomous driving under the California DMV testing permits, with a safety driver on board or without one (driverless testing): the collision reports and the annual mileage reports are required of the holders of these two permits \citep{CCR22748,CCR22750}. Commercial driverless service operates under a separate deployment permit, whose holders were not required to report their mileage or collisions to the DMV until new regulations took effect in April 2026 \citep{CADMVAVIM2026}. It is therefore outside the scope of the analysis: its mileage is not part of $N_A(t)$, and we do not add the crashes that operators report for it under federal and state passenger-service rules \citep{NHTSASGO,CPUCAV}. Available commercial-service crash and mileage records do not provide a sufficiently consistent and comprehensive basis for inclusion in the main analysis. We discuss these limitations and present an exploratory extension using commercial-service data in \suppref{sec-appendix-commercial}.

\paragraph{AV mileage.} The DMV mileage reports give, for every test vehicle, the miles driven in autonomous mode in each month, in separate files for testing with a safety driver and for driverless testing \citep{CADMVAVdisengagement}. These miles are statewide, whereas our crash counts are restricted to San Francisco. We estimate the San Francisco part of each operator's miles by the share of its California crashes in the NHTSA Standing General Order incident reports \citep{NHTSASGO} that occurred in San Francisco (by year for Waymo with a safety driver, the largest fleet, and pooled over 2021--2025 for the other operators), assign no miles to operators without any reported crash in the city, and sum the result over operators and permit types. For Waymo's driverless testing, the public reports do not distinguish testing from commercial service; we use the San Francisco share of Waymo's driverless crashes and examine the two extreme cases, in which none or all of these miles are driven in the city. The resulting $N_A(t)$ is $3.34$, $4.86$, $6.97$, $2.95$ and $4.51$ million miles in 2021--2025 (DMV reporting years, December to November), against $4.12$, $5.73$, $9.07$, $4.49$ and $9.08$ million miles statewide. The two extreme cases change $N_A(t)$ by at most $0.05$ million miles before 2023, and most in 2025 (from $2.24$ to $6.12$ million miles); their effect on the results is discussed in \Cref{sec-limitations}.

\paragraph{Zones and ride-hailing demand.}
The finest spatial units available to us are \emph{transportation analysis zones} (TAZs), the standard areal units of metropolitan travel modeling. We use the TAZ boundaries defined in SFCTA's \emph{TNCs Today} dataset \citep{TNC}, which also supplies estimated Uber and Lyft pickups and dropoffs per TAZ from a 2016 sample, used as a static proxy for ride-hailing demand.

\paragraph{Land use and road network.}
Parcel-level land use from the San Francisco Open Data Portal \citep{DataSF} is assigned to primary categories (residential, commercial, medical, industrial, retail, visitor accommodation). TAZ-level land-use shares are computed by intersecting parcel polygons with TAZ boundaries. Road segments from OpenStreetMap \citep{OSM} supply intersection density, bus-lane share, mean speed, and related network summaries.
We also extracted streetscape characteristics, such as lane count, bike and bus lanes, crosswalks, pavement and slope, from Google Street View images with a vision-language model. They are not used in the main model: adding them to the candidate pool improved prediction little and made transfer between regions worse (\suppref{sec-appendix-vlm}).

\medskip

\subsection{From TAZs to the modeling panel}\label{sec-panel-construction}

Most of the 981 TAZs contain no AV crashes in a given year. We therefore aggregate TAZs into larger contiguous superzones before fitting the model.

\subsubsection{TAZ-level static descriptors}\label{sec-taz-descriptors}

We first summarize each TAZ by three time-invariant descriptors: residential floor-area share, intersection density, and the share of road segments with a bus lane. These are obtained by spatially joining the land-use polygons and road segments of \Cref{sec-data-sources} to each zone. Collected across all $981$ TAZs, they form a descriptor matrix whose rows are zones and whose columns are these three variables; where a TAZ is missing a value, we impute it with the mean of that column. The descriptors serve both as the inputs to clustering and as building blocks for the superzone-level static features assembled later.

\subsubsection{Superzone formation}\label{sec-geographic-aggregation}

\begin{figure}[H]
     \centering
     \includegraphics[width=0.5\linewidth]{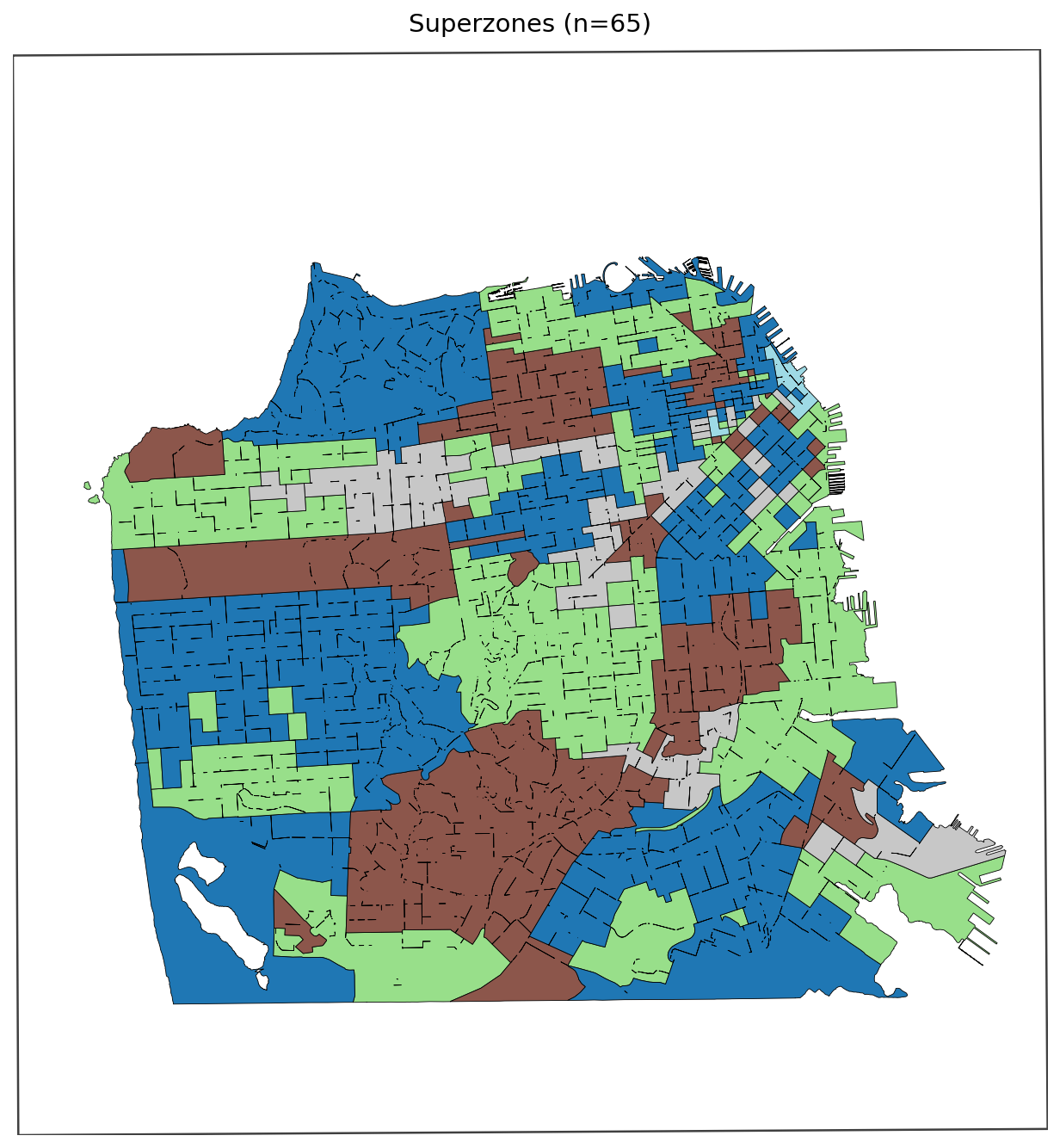}
     \caption{Superzone map of San Francisco.}
     \label{fig: superzone map}
\end{figure}

We merge the $981$ TAZs into contiguous superzones by spatially constrained Ward agglomerative clustering \citep{Ward63}: starting from one cluster per TAZ, each step merges the pair of adjacent clusters that least increases the within-cluster variance of the standardized descriptors and TAZ coordinates, until $70$ clusters remain. Removing the clusters that form small islands in the San Francisco TAZ layer leaves $K=65$ superzones (\Cref{fig: superzone map}), over which the TAZ-to-superzone mapping is held fixed. \suppref{sec-appendix-superzones} gives the details.

\subsubsection{Superzone-year panel assembly}\label{sec-feature-engineering}

With superzones fixed, we aggregate TAZ-level features to the superzone level and assemble the modeling panel. Static covariates describe land use, ride-hailing intensity, and road-network characteristics. Dynamic covariates summarize annual HV crash patterns, including crash timing, weather and road conditions, severity, intersection involvement, and pedestrian or bicycle involvement. We additionally construct the interaction terms listed in \suppref{sec-appendix-data}. Annual HV and AV fleet-mileage terms, \(N_H\) and \(N_A\), are joined from the external mileage series.

%\emph{Static} superzone features summarize time-invariant characteristics: land-use composition, ride-hailing intensity (summed across constituent TAZs), and road-network features (segment counts, total length, mean lanes, speed, and volume, together with length-weighted shares of bus lanes, bike lanes, crosswalks, pavement type, and slope grade). Intensity variables receive per-area densities and log transforms to stabilize heavy-tailed covariates.

%\emph{Dynamic} features are computed for each superzone and calendar year. We geocode HV crashes to superzones and summarize counts together with composition shares (time of day, lighting, weather, road surface, severity, intersection involvement, pedestrian or bicycle involvement, and weekend share); we also compute fatality-related summaries and AV crash counts (autonomous mode only). Annual fleet-exposure terms $N_H$ and $N_A$ (million vehicle-miles) are joined from external mileage tables. Temporal features---one- and two-year lags, rolling means, year-over-year trends, and log transforms---are constructed for a prespecified set of dynamic columns. Pairwise interaction terms (e.g., steep slope $\times$ wet-road share) are formed as products of parent features. Superzones with no road-segment coverage are dropped.

%complete list and description in the appendix?

\section{Experimental design}\label{sec-experiment-design}

We evaluate our model using the San Francisco data described in \Cref{sec-data}. We conduct two sets of experiments: (i) temporal holdouts, which assess prediction in a later year, and (ii) spatial holdouts, which assess prediction in a region whose AV crash records are excluded from training. Below we describe the experimental design, model-fitting procedure, evaluation metrics, and uncertainty analysis.

\subsection{Temporal and spatial holdout experiments}\label{sec-holdout-experiments}

In both temporal and spatial experiments, we divide the data by year into training and test years, using 2024 and 2025 as separate test years. For the 2024 test year, the training years are 2021--2023; for the 2025 test year, they are 2021--2024. Within the training years we distinguish an \emph{initial training window}, which excludes the last training year (2021--2022 for the 2024 test year and 2021--2023 for the 2025 test year), from the \emph{full training window} (all training years). The initial window is used only to screen and transform the candidate features (\Cref{sec-feature-model-selection}); feature selection and coefficient estimation use the full training window. The test-year AV crash data is used only for evaluating the final model.

\paragraph{Temporal holdouts.} We fit our model using data from earlier years across all zones, and then predict AV crash counts in these zones for a held-out test year. These experiments assess prediction performance over time within the same city.

\begin{figure}[h]
\centering
\includegraphics[width=0.4\linewidth]{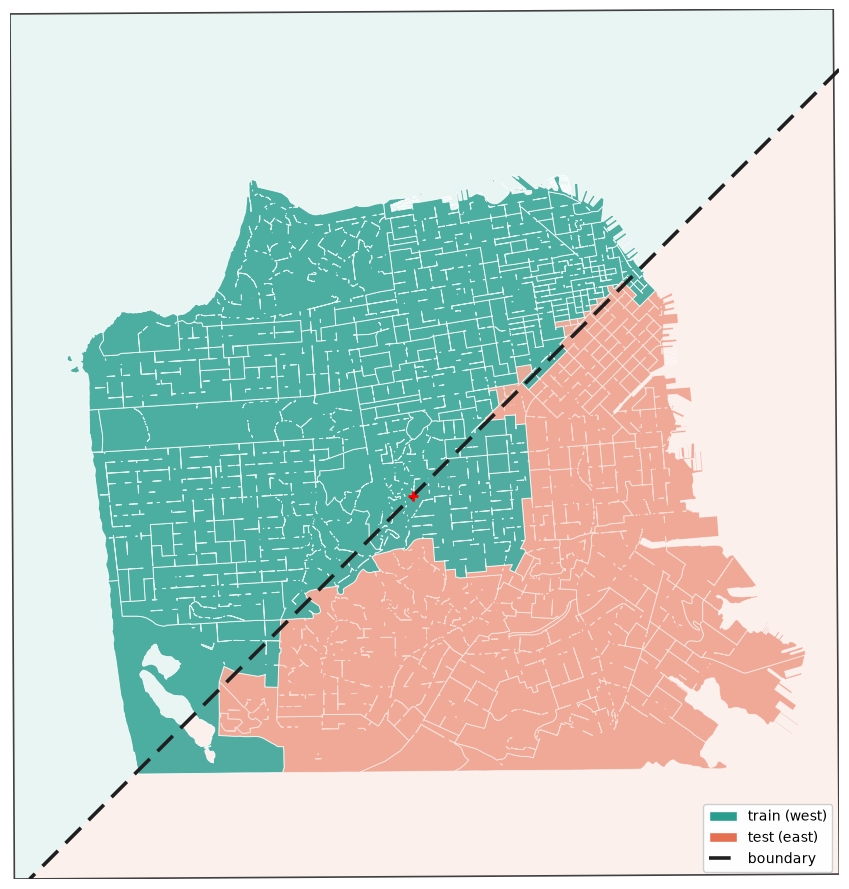}
\caption{Western/eastern spatial split of San Francisco.}
\label{fig:geosplit}
\end{figure}

\paragraph{Spatial holdouts.}
We divide San Francisco into western and eastern regions, as shown in \Cref{fig:geosplit}. We fit and select the model using data from one region in earlier years, and then predict AV crash counts in the other region for the test year. We evaluate both directions, west-to-east and east-to-west, for 2024 and 2025, which gives four spatial holdout experiments. These experiments are motivated by the target setting in which AV crash labels are unavailable for a new geographic region but HV crash data are available to construct the local baseline. We therefore exclude all AV crash observations from the held-out region during fitting and model selection and evaluate predictions only after the model has been fixed.

%The held-out region's AV crash data is excluded from fitting and model selection. Prediction in that region uses its HV records and zone characteristics. These experiments assess transfer between regions within San Francisco, which aims to mimic transfer between cities.

\begin{figure}[h]
    \centering
    \includegraphics[width=0.85\linewidth]{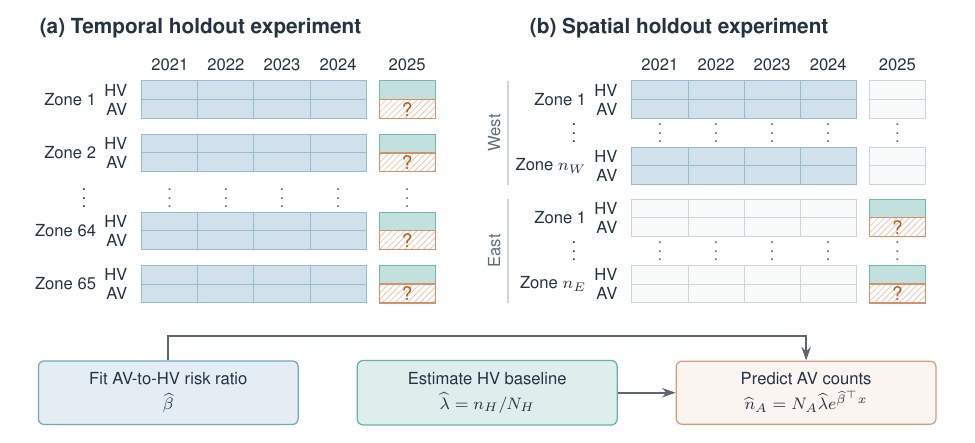}
    \caption{Temporal and spatial holdout experiments, illustrated for the 2025 test year. \label{fig:holdout-illustration}}
\end{figure}

\Cref{fig:holdout-illustration} illustrates the two holdout experiments for the 2025 test year using the same-year HV baseline. In the temporal experiment, the AV-to-HV multiplier coefficient $\widehat{\beta}$ is fitted using HV and AV crash counts from all zones in 2021--2024. In the spatial experiment, fitting $\widehat{\beta}$ uses only western zones from 2021--2024, and predictions are made for eastern zones in 2025. In both cases, HV data from the prediction zones in 2025 is used to estimate the baseline $\widehat{\lambda}$, which is combined with the fitted AV-to-HV multiplier coefficient $\widehat{\beta}$ to predict AV counts. The corresponding AV data is withheld from fitting and model selection, and is used only for evaluation.

\subsection{Model fitting and feature selection}\label{sec-feature-model-selection}

Because AV crashes are rare, we fit the model on a small subset of the zone characteristics, chosen by forward stepwise selection with the Bayesian information criterion (BIC) \citep{Efroymson1960,schwarz1978}. The procedure has four steps: the candidates are screened, transformed, and selected, and the selected coefficients are estimated without penalty. All four steps are run separately for each configuration, use no data from the test year, and, in the spatial holdouts, use only the training region. The exact rules, the resulting candidate pools and the BIC values along each selection path are given in \suppref{sec-appendix-preprocessing}.

\paragraph{Screening and transformation.} These steps use only the characteristics of the zone-years in the initial training window (\Cref{sec-holdout-experiments}), not their crash counts. (i) The Uber pickup-plus-dropoff density is removed, because it is exactly the sum of the pickup and dropoff densities, so the three coefficients would not be identifiable. (ii) A characteristic is kept if its average over these years is nonzero in at least $10\%$ of the zones and in at least $8$ zones, if its standard deviation across zones is at least $10^{-12}$, and, for a binary characteristic, if no value is taken by more than $90\%$ of the zones. (iii) Every kept characteristic $x_j$ that is nonnegative and exceeds $1$ in at least one zone-year (counts and densities, as opposed to shares) is replaced by $\log(1+x_j)$, which limits the influence of its long right tail on the log-linear risk multiplier \citep{kuhn2013applied}. (iv) Near-duplicates are removed: as long as some pair of characteristics has an absolute Pearson correlation above $0.9$, we take the most correlated pair and drop the member with the larger mean absolute correlation with the other characteristics \citep{kuhn2008caret}. The resulting pools contain $28$ to $31$ candidates.

\paragraph{Forward selection and fit.} Selection and estimation use the full training window. For a set $S$ of candidates, let $\widehat\beta_S$ minimize the profiled negative log-likelihood $\widetilde{L}(\beta)$ in \eqref{eqn-profile-likelihood-simplified} over coefficient vectors made of an intercept and the coefficients of the features in $S$, and let
\begin{equation}\label{eqn-bic}
    \mathrm{BIC}(S) = 2\,\widetilde{L}(\widehat\beta_S) + (|S|+1)\log n ,
\end{equation}
where $n$ is the number of zone-years in the full training window. By Proposition \ref{lem-profile-likelihood}, $\widetilde{L}$ and the profile likelihood $L$ differ by a constant that depends neither on $\beta$ nor on $S$, so differences of \eqref{eqn-bic} between feature sets are those of the usual criterion. Starting from the intercept-only model ($S=\emptyset$, a constant multiplier $e^{\beta_0}$, which also serves as a benchmark in \Cref{sec-benchmarks}), each step adds the candidate that lowers BIC the most, and selection stops when no candidate lowers it by more than $10^{-9}$. The final model is the unpenalized estimate $\widehat\beta_S$ for the selected set $S$. The numerical solver is described in \suppref{sec-appendix-optimization}.

\paragraph{Why BIC-based forward selection.} The AV outcome is too sparse to tune a penalty on held-out data: there are $38$ to $80$ AV crashes per year across $65$ zones, and $68\%$ of zone-years have none (\suppref{sec-appendix-sparsity}). BIC requires no held-out data, so all training years are used for estimation; it is consistent for model selection in exponential-family regression \citep{haughton1988,shao1997}; and the unpenalized fit keeps the coefficients on the scale of the features. \suppref{sec-appendix-preprocessing} compares this choice with penalized alternatives.

\subsection{Benchmarks}\label{sec-benchmarks}

We compare the model with selected zone characteristics against two simpler benchmarks.
\begin{enumerate}
    \item Intercept-only joint Poisson model. This benchmark uses the same specification as the selected-feature model, but replaces the feature-dependent AV-to-HV multiplier $r(i,t)=e^{\beta^\top x(i,t)}$ by a constant $r(i,t)=e^{\beta_0}$. It uses the same contemporaneous HV counts, fleet mileages, and HV baseline as our model. Its predictions, $n_H(i,t)\,N_A(t)\,e^{\widehat\beta_0}/N_H(t)$, are proportional to each zone's HV crash count, so it ranks zones exactly by their HV crashes and measures how much of the AV crash pattern the HV crash map alone reproduces. We evaluate it in both temporal and spatial experiments to assess whether zone characteristics improve predictions beyond this simpler model.
    \item Previous-year AV crash counts. This benchmark predicts each zone's AV crash count directly by its observed AV crash count in the previous year. It provides a comparison based on AV records alone. We use it only in the temporal experiments, since the spatial experiments exclude AV records from the prediction region.
\end{enumerate}

\subsection{Evaluation metrics}\label{sec-evaluation}

We evaluate both the accuracy of predicted crash counts and the ranking of zones based on the counts. For count accuracy, we report $R^2$ and mean absolute error (MAE). We also report total predicted and observed crashes.

We further use Kendall's $\tau_b$ \citep{kendall1945ties} to assess whether predicted and observed crash counts rank zones in the same order. For each pair of zones, the rankings agree if the zone with the higher predicted count also has the higher observed count; they disagree if the ordering is reversed. Kendall's $\tau_b$ summarizes this agreement across all pairs of zones, with an adjustment for tied counts. Its values range from $-1$ to $1$: values close to $1$ indicate strong agreement, values close to $-1$ indicate reversed rankings, and values near zero indicate little net agreement. The tie adjustment is important because many zones have the same observed count, often zero. This metric assesses whether the model recovers the relative ordering of zones, even when its predicted counts differ from the observed counts. This is useful for safety prioritization because it helps identify potentially high-risk areas.

\subsection{Uncertainty analysis}\label{sec-uncertainty-analysis}

We quantify uncertainty with three pipelines, each of which targets one source of variability. Each pipeline uses $B=200$ random draws and reports the 2.5th and 97.5th percentiles of the draws as a 95\% interval. 

\emph{Uncertainty of the estimated Poisson mean.} \pipeOne{} resamples the training data. We draw a random weight for every training zone, shared by all training years of that zone, refit the coefficients of the selected features by minimizing the weighted profiled negative log-likelihood, and recompute the estimated expected test-set total $\sum_i \widehat{\lambda}(i,t) N_A(t) e^{\widehat\beta^\top x(i,t)}$. Its output is an estimated mean, not a count: no crash counts are simulated, and the interval is a confidence interval for the expected total. The coefficient intervals are computed from the same refits.

\emph{Uncertainty of the crash counts.} \pipeTwo{} is a parametric bootstrap. It keeps the fitted means fixed, draws independent Poisson counts with these means for every test zone, and sums them, which gives the Poisson variability of the observed total around a known mean. Its output is a simulated count, and its interval is a prediction interval for the observed total.

\emph{Uncertainty of the test metrics.} \pipeFour{} keeps the fitted predictions fixed, draws a random weight for every test zone, and recomputes $R^2$, MAE and Kendall's $\tau_b$ as weighted statistics.

The random weights of \pipeOne{} and \pipeFour{} are Dirichlet weights with all parameters equal to $4$, and the deviation from the unweighted value is doubled: the deviation of each refitted coefficient vector in \pipeOne{}, and that of each recomputed metric in \pipeFour{}. This random-weighting scheme \citep{zheng1987random,tu1987edgeworth} is a variant of the Bayesian bootstrap \citep{rubin1981bayesian} whose weights match the first three moments of the multinomial weights of the ordinary bootstrap \citep{efron1979}. We use random weights rather than resampling the zones with replacement. Since there are few zones and the AV crashes are concentrated in a few of them, a resample, which leaves out about a third of the zones in each draw, can lose most of the AV crashes. With positive weights, every zone contributes to every refit.
%Training zones, rather than zone-years, are reweighted because the residuals of the fitted model are positively correlated across years within a zone. 
The same three pipelines are applied to the intercept-only model. The exact definitions are given in \suppref{sec-appendix-bootstrap}.

\section{Experimental results}\label{sec-results}

We report predictive performance under temporal and spatial holdouts, followed by uncertainty and coefficient-stability analyses.

\subsection{Temporal holdout results}\label{sec-results-rolling}

In \Cref{tab:rolling-2024,tab:rolling-2025}, we present the out-of-sample predictive performance in the temporal holdout experiments, for the test years 2024 and 2025, respectively. Each metric is followed by its 95\% \pipeFour{} interval, which reflects the variability of the metric across test zones. The last column gives the 95\% \pipeTwo{} prediction interval for the observed total, an interval for simulated crash counts that reflects the Poisson variability of the counts around the fitted means (\Cref{sec-uncertainty-analysis}). The estimation uncertainty of the means is reported separately in \Cref{sec-stability-summary}.

\begin{table}[htbp]
  \centering
  \caption{Temporal holdout results for the 2024 test year. The observed total is $38$ AV crashes. ``Features'' is the number of selected non-intercept features. Brackets give 95\% \pipeFour{} intervals. ``Predicted total'' is the sum of the fitted means over the $65$ test zones; the last column is the 95\% \pipeTwo{} prediction interval for the total count.}
  \label{tab:rolling-2024}
  {\small\setlength{\tabcolsep}{2pt}%
  \begin{tabular}{lcccccc}
    \hline
    Model & Features & $R^{2}$ & MAE & Kendall $\tau_b$ & Predicted total & \pipeTwo{} \\
    \hline
%%BEGIN TAB:tab_rolling_2024 (generated by make_tables.py; do not edit by hand)
Joint Poisson & $4$ & $0.56$ {\scriptsize $[0.28,\,0.86]$} & $0.44$ {\scriptsize $[0.26,\,0.60]$} & $0.53$ {\scriptsize $[0.43,\,0.64]$} & $37.0$ & $[27,\,52]$ \\
Joint Poisson (intercept-only) & $0$ & $0.58$ {\scriptsize $[0.33,\,0.80]$} & $0.48$ {\scriptsize $[0.32,\,0.68]$} & $0.54$ {\scriptsize $[0.40,\,0.64]$} & $40.9$ & $[30,\,55]$ \\
Previous-year baseline & N/A & $-0.38$ & $0.83$ & $0.45$ & $66$ & N/A \\
%%END TAB:tab_rolling_2024
    \hline
  \end{tabular}}
\end{table}

\begin{table}[htbp]
  \centering
  \caption{Temporal holdout results for the 2025 test year. The observed total is $46$ AV crashes. ``Features'' is the number of selected non-intercept features. Brackets give 95\% \pipeFour{} intervals. ``Predicted total'' is the sum of the fitted means over the $65$ test zones; the last column is the 95\% \pipeTwo{} prediction interval for the total count.}
  \label{tab:rolling-2025}
  {\small\setlength{\tabcolsep}{2pt}%
  \begin{tabular}{lcccccc}
    \hline
    Model & Features & $R^{2}$ & MAE & Kendall $\tau_b$ & Predicted total & \pipeTwo{} \\
    \hline
%%BEGIN TAB:tab_rolling_2025 (generated by make_tables.py; do not edit by hand)
Joint Poisson & $3$ & $0.72$ {\scriptsize $[0.34,\,0.86]$} & $0.66$ {\scriptsize $[0.42,\,0.90]$} & $0.51$ {\scriptsize $[0.37,\,0.62]$} & $64.4$ & $[51,\,82]$ \\
Joint Poisson (intercept-only) & $0$ & $0.49$ {\scriptsize $[0.10,\,0.60]$} & $0.77$ {\scriptsize $[0.46,\,1.17]$} & $0.46$ {\scriptsize $[0.29,\,0.57]$} & $59.5$ & $[46,\,75]$ \\
Previous-year baseline & N/A & $0.50$ & $0.62$ & $0.53$ & $38$ & N/A \\
%%END TAB:tab_rolling_2025
    \hline
  \end{tabular}}
\end{table}

The joint Poisson model yields $R^2=0.56$ in 2024 and $0.72$ in 2025, compared with $-0.38$ and $0.50$ for the previous-year baseline. The intercept-only joint model performs similarly to the selected-feature model in 2024 ($R^2=0.58$ versus $0.56$; MAE $0.48$ versus $0.44$), but less well in 2025 ($R^2=0.49$ versus $0.72$; MAE $0.77$ versus $0.66$). Because the intercept-only predictions are proportional to each zone's HV crash count, this comparison isolates what the zone characteristics add to the HV crash map alone. Their rankings are similar: adding features changes Kendall's $\tau_b$ by $-0.01$ in 2024 and $+0.05$ in 2025. In 2024, these aggregate similarities conceal substantial changes to individual predictions: among zones with at least one HV crash, the selected-feature predictions range from $0.02$ to $2.51$ times the intercept-only predictions. Their gains and losses largely offset, and the intercept-only model also has slightly lower Poisson deviance ($44.3$ versus $45.6$). In 2025, the increase in $R^2$ from $0.55$ with the first two features to $0.72$ with the third depends on the log fatality count, selected in only $9\%$ of reweighted feature-selection runs (\Cref{sec-coef-stability}). Thus, the improvement in 2025 should not be taken as evidence of a stable feature effect. The differences should also be interpreted against the wide zone-reweighting intervals reported in the tables; these separate intervals do not test the difference between models.

Calibration of the aggregate counts differs sharply between years. In 2024, the selected-feature and intercept-only models predict $37.0$ and $40.9$ crashes, respectively, against $38$ observed; both \pipeTwo{} intervals contain the observed total. In 2025, both overpredict: $64.4$ and $59.5$ versus $46$ observed. The selected-feature model's \pipeTwo{} interval $[51,82]$ excludes $46$, while $46$ is the lower endpoint of the intercept-only interval $[46,75]$. The previous-year baseline instead overpredicts in 2024 ($66$ versus $38$) and underpredicts in 2025 ($38$ versus $46$).

The 2025 overprediction is consistent with a temporal shift in the recorded AV-to-HV crash-rate ratio. The citywide ratio $\big(\sum_i n_A(i,t)/N_A(t)\big)\big/\big(\sum_i n_H(i,t)/N_H(t)\big)$ equals $14.4$, $18.6$, $10.7$, $13.0$, and $10.7$ in 2021--2025, respectively (\suppref{sec-appendix-sparsity}). Because AV and HV records have different reporting scopes (\Cref{sec-data-sources}), these levels should not be interpreted as a comparison of fleet safety. The corresponding pooled training ratios are $13.9$ for 2021--2023 and $13.7$ for 2021--2024. The test-year ratios are therefore $0.94$ and $0.78$ of their training counterparts. Rescaling the intercept-only totals by these factors gives $38.3$ for 2024 and $46.6$ for 2025, close to the observed totals. This calculation illustrates the sensitivity of aggregate predictions to the year-specific ratio; it is an explanatory, retrospective adjustment, not a feasible prospective correction. Changes in deployment, reporting composition, or the estimated share of statewide AV mileage assigned to San Francisco could contribute to the shift (\Cref{sec-limitations}). A common rescaling changes count error but not zone rankings.

\begin{figure}[tbp]
\begin{subfigure}{0.47\textwidth}
\includegraphics[width=0.95\linewidth]{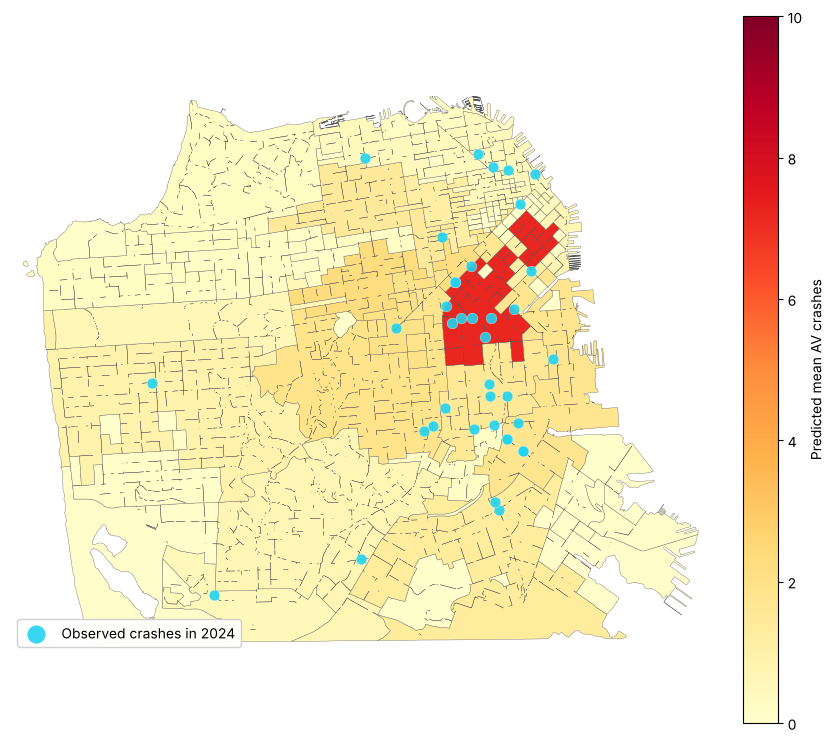}
\caption{2024 test year}
\label{fig:subim1}
\end{subfigure}
\begin{subfigure}{0.47\textwidth}
\includegraphics[width=0.95\linewidth]{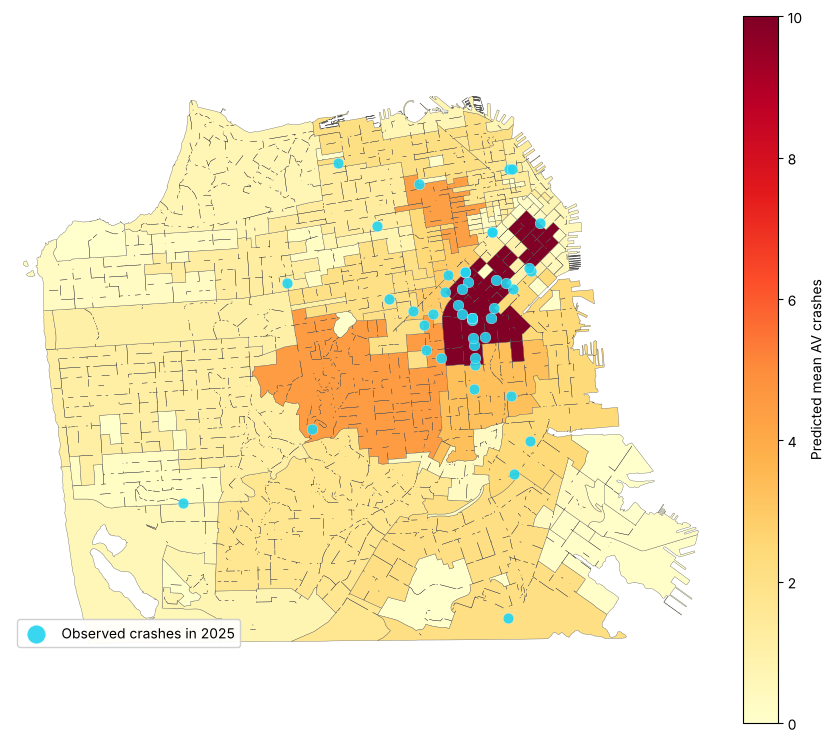}
\caption{2025 test year}
\label{fig:subim2}
\end{subfigure}
\caption{Temporal holdout predictions from the joint Poisson model. Shading indicates predicted AV crash counts for each zone, and cyan points mark observed AV crash locations in the test year. All four maps in \Cref{fig:image2,fig:geo-image2} use the same color scale, from $0$ to $10$ predicted crashes.}
\label{fig:image2}
\end{figure}

\Cref{fig:image2} plots the predicted counts and observed crash locations. For both test years, the predicted and observed AV crashes show broadly consistent spatial patterns, with higher predicted counts in areas where observed crashes are concentrated.

\subsection{Spatial holdout results}\label{sec-results-geo}

\Cref{tab:geo-2024,tab:geo-2025} report spatial holdouts in both directions (west-to-east and east-to-west) for 2024 and 2025.

\begin{table}[tbp]
  \centering
  \caption{Spatial holdout results for the 2024 test year, for training in the western region and testing in the eastern region (West$\to$East), and conversely (East$\to$West). ``Features'' is the number of selected non-intercept features. Brackets give 95\% \pipeFour{} intervals. ``Predicted total'' is the sum of the fitted means over the test region; the last column is the 95\% \pipeTwo{} prediction interval for the total count.}
  \label{tab:geo-2024}
  {\small\setlength{\tabcolsep}{2pt}%
  \begin{tabular}{lcccccc}
    \hline
    Model & Features & $R^{2}$ & MAE & Kendall $\tau_b$ & Predicted total & \pipeTwo{} \\
    \hline
%%BEGIN TAB:tab_geo_2024 (generated by make_tables.py; do not edit by hand)
\multicolumn{7}{l}{\textit{West$\to$East, observed test-region total $26$}}\\
Joint Poisson & $3$ & $0.70$ {\scriptsize $[0.44,\,0.86]$} & $0.59$ {\scriptsize $[0.32,\,0.87]$} & $0.63$ {\scriptsize $[0.51,\,0.75]$} & $25.9$ & $[17,\,37]$ \\
Joint Poisson (intercept-only) & $0$ & $0.69$ {\scriptsize $[0.40,\,0.93]$} & $0.56$ {\scriptsize $[0.31,\,0.90]$} & $0.66$ {\scriptsize $[0.53,\,0.80]$} & $26.9$ & $[17,\,40]$ \\
\hline
\multicolumn{7}{l}{\textit{East$\to$West, observed test-region total $12$}}\\
Joint Poisson & $3$ & $0.35$ {\scriptsize $[-0.05,\,0.65]$} & $0.31$ {\scriptsize $[0.17,\,0.46]$} & $0.51$ {\scriptsize $[0.35,\,0.64]$} & $10.9$ & $[6,\,18]$ \\
Joint Poisson (intercept-only) & $0$ & $0.29$ {\scriptsize $[-0.20,\,0.65]$} & $0.33$ {\scriptsize $[0.19,\,0.48]$} & $0.44$ {\scriptsize $[0.29,\,0.59]$} & $14.8$ & $[7,\,23]$ \\
%%END TAB:tab_geo_2024
    \hline
  \end{tabular}}
\end{table}

\begin{table}[tbp]
  \centering
  \caption{Spatial holdout results for the 2025 test year, for training in the western region and testing in the eastern region (West$\to$East), and conversely (East$\to$West). ``Features'' is the number of selected non-intercept features. Brackets give 95\% \pipeFour{} intervals. ``Predicted total'' is the sum of the fitted means over the test region; the last column is the 95\% \pipeTwo{} prediction interval for the total count.}
  \label{tab:geo-2025}
  {\small\setlength{\tabcolsep}{2pt}%
  \begin{tabular}{lcccccc}
    \hline
    Model & Features & $R^{2}$ & MAE & Kendall $\tau_b$ & Predicted total & \pipeTwo{} \\
    \hline
%%BEGIN TAB:tab_geo_2025 (generated by make_tables.py; do not edit by hand)
\multicolumn{7}{l}{\textit{West$\to$East, observed test-region total $32$}}\\
Joint Poisson & $3$ & $0.52$ {\scriptsize $[0.34,\,0.56]$} & $1.02$ {\scriptsize $[0.39,\,1.96]$} & $0.50$ {\scriptsize $[0.33,\,0.67]$} & $30.8$ & $[22,\,43]$ \\
Joint Poisson (intercept-only) & $0$ & $0.57$ {\scriptsize $[0.16,\,0.67]$} & $1.03$ {\scriptsize $[0.48,\,1.70]$} & $0.51$ {\scriptsize $[0.32,\,0.66]$} & $35.3$ & $[24,\,50]$ \\
\hline
\multicolumn{7}{l}{\textit{East$\to$West, observed test-region total $14$}}\\
Joint Poisson & $2$ & $-0.30$ {\scriptsize $[-2.18,\,0.73]$} & $0.53$ {\scriptsize $[0.34,\,0.71]$} & $0.40$ {\scriptsize $[0.18,\,0.58]$} & $24.8$ & $[16,\,34]$ \\
Joint Poisson (intercept-only) & $0$ & $-0.06$ {\scriptsize $[-1.52,\,0.73]$} & $0.50$ {\scriptsize $[0.33,\,0.67]$} & $0.40$ {\scriptsize $[0.24,\,0.57]$} & $24.8$ & $[16,\,36]$ \\
%%END TAB:tab_geo_2025
    \hline
  \end{tabular}}
\end{table}

In west-to-east transfer, the joint model has $R^2=0.70$ in 2024 and $0.52$ in 2025. The intercept-only model performs comparably ($0.69$ and $0.57$, respectively), with similar MAE in both years. Aggregate predictions are close to observed totals: $25.9$ versus $26$ in 2024 and $30.8$ versus $32$ in 2025. Both \pipeTwo{} intervals contain the observed counts.

East-to-west transfer is less accurate, particularly in 2025. In 2024, the joint model achieves $R^2=0.35$ compared with $0.29$ for the intercept-only model and predicts $10.9$ crashes against $12$ observed. In 2025, both $R^2$ values are negative ($-0.30$ and $-0.06$), and both models predict approximately $24.8$ crashes against $14$ observed; their count-prediction intervals exclude $14$. Although the two 2025 models predict the same regional total, their allocations differ: across zones with at least one HV crash, their prediction ratios range from $0.18$ to $8.1$. The selected model assigns more crashes to several zones with high ride-hailing dropoff density or industrial land-use share where no AV crashes were observed.

The western test region contains only $12$ crashes in 2024 and $14$ in 2025, compared with $26$ and $32$ in the eastern region. With few nonzero outcomes and limited between-zone variation, moderate count errors can produce negative or highly unstable $R^2$; the joint model's \pipeFour{} $R^2$ intervals span $[-0.05,0.65]$ and $[-2.18,0.73]$ in the two east-to-west tests. Kendall's $\tau_b$ nevertheless ranges from $0.40$ to $0.63$ across all four spatial tests, indicating moderate agreement in zone rankings, not necessarily accurate absolute counts or identified per-mile risks.

\begin{figure}[tbp]
\begin{subfigure}{0.47\textwidth}
\includegraphics[width=0.95\linewidth]{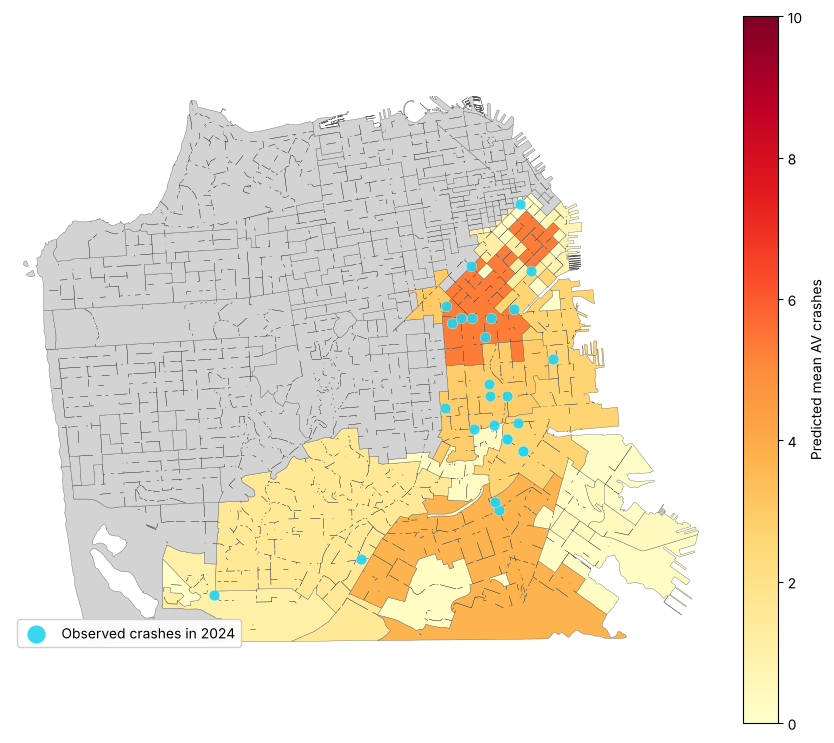}
\caption{2024 test year}
\label{fig:geosubim1}
\end{subfigure}
\begin{subfigure}{0.47\textwidth}
\includegraphics[width=0.95\linewidth]{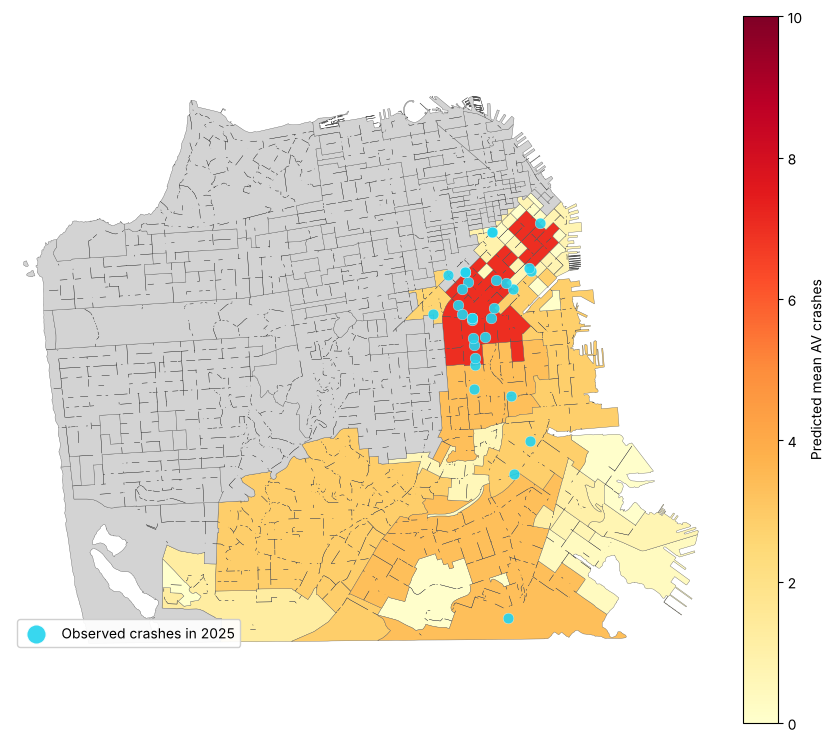}
\caption{2025 test year}
\label{fig:geosubim2}
\end{subfigure}
\caption{West-to-east spatial holdout predictions from the joint Poisson model with selected zone characteristics. Shading indicates predicted AV crash counts in the eastern test region, and cyan points mark observed AV crash locations there. The western training region is shown in gray. All four maps in \Cref{fig:image2,fig:geo-image2} use the same color scale, from $0$ to $10$ predicted crashes.}
\label{fig:geo-image2}
\end{figure}

\Cref{fig:geo-image2} maps the west-to-east predictions. Higher predicted counts occur in the northeastern part of the eastern test region, where observed crashes are concentrated; some crashes occur farther south in zones assigned lower means. Across all six temporal and spatial tests, adding features raises $R^2$ in two, changes it little in two, and reduces it in two. Its effect on Kendall's $\tau_b$ is at most $0.07$ (\Cref{tab:rolling-2024,tab:rolling-2025,tab:geo-2024,tab:geo-2025}). The evidence for improved spatial transfer from the selected features is therefore limited.

\subsection{Uncertainty analysis}\label{sec-uncertainty-attribution}

The uncertainty analyses lead to two conclusions: estimation uncertainty alone does not explain the 2025 overprediction, and, because a few zones dominate the count errors, $R^2$ is estimated less precisely than Kendall's $\tau_b$.

\subsubsection{\texorpdfstring{Estimation uncertainty}{Estimation uncertainty}}\label{sec-stability-summary}

\Cref{tab:p1-summary} summarizes \pipeOne{} reweighting intervals for the expected test-set total $\sum_i \lambda(i,t) N_A(t)e^{\beta^\top x(i,t)}$. These intervals describe variation in the fitted mean under reweighting of training zones; unlike the \pipeTwo{} intervals in the holdout tables, they do not simulate Poisson crash counts. They should therefore not be assessed by whether they contain the observed total. The reported percentile intervals quantify sensitivity to the specified reweighting procedure rather than covering every source of model and measurement uncertainty.

\begin{table}[tbp]
\centering
\caption{Estimation uncertainty of the expected test-set total (\pipeOne{}). The entries are estimated means, not counts. ``Point'' is the sum of the fitted means over the test zones, ``Median'' the median of the $200$ \pipeOne{} draws, and ``95\% CI'' their 2.5th and 97.5th percentiles.}
\label{tab:p1-summary}
{\small
\begin{tabular}{llcccccc}
\hline
 & & \multicolumn{3}{c}{Joint Poisson} & \multicolumn{3}{c}{Joint Poisson (intercept-only)} \\
Setting & Test year & Point & Median & 95\% CI & Point & Median & 95\% CI \\
\hline
%%BEGIN TAB:tab_p1 (generated by make_tables.py; do not edit by hand)
Temporal & 2024 & $37.0$ & $37.9$ & $[31.3,\,45.0]$ & $40.9$ & $40.8$ & $[31.1,\,50.8]$ \\
Temporal & 2025 & $64.4$ & $64.7$ & $[55.5,\,77.4]$ & $59.5$ & $59.5$ & $[44.2,\,72.7]$ \\
West$\to$East & 2024 & $25.9$ & $25.9$ & $[20.1,\,33.4]$ & $26.9$ & $27.0$ & $[19.4,\,34.9]$ \\
West$\to$East & 2025 & $30.8$ & $30.8$ & $[24.0,\,40.3]$ & $35.3$ & $35.1$ & $[27.5,\,45.5]$ \\
East$\to$West & 2024 & $10.9$ & $10.9$ & $[8.1,\,14.7]$ & $14.8$ & $14.5$ & $[9.3,\,21.4]$ \\
East$\to$West & 2025 & $24.8$ & $24.5$ & $[19.0,\,29.4]$ & $24.8$ & $24.2$ & $[15.9,\,35.9]$ \\
%%END TAB:tab_p1
\hline
\end{tabular}}
\end{table}

The \pipeOne{} intervals of the joint model are narrower than its \pipeTwo{} count intervals in every configuration, so the Poisson variability of the counts, rather than the estimation of the coefficients, dominates the uncertainty of a predicted total. Estimation uncertainty also does not account for the 2025 temporal overprediction: even the lower bound of the joint model's \pipeOne{} interval ($55.5$) exceeds the observed count ($46$). Additional uncertainty summaries appear in \suppref{sec-appendix-results}.

\subsubsection{\texorpdfstring{Uncertainty of the test metrics}{Uncertainty of the test metrics}}\label{sec-metric-uncertainty}

The \pipeFour{} intervals show that $R^2$ is fragile in this setting. The test sets contain only $12$--$46$ AV crashes, with no crash in $66\%$--$78\%$ of zones (\suppref{sec-appendix-sparsity}), so a few high-count zones dominate the total sum of squares: in 2025, one zone with $19$ crashes contributes $88\%$ of it in the temporal test and $91\%$ in the west-to-east test. The $R^2$ intervals are correspondingly wide, with widths of up to $2.91$ in the 2025 east-to-west test, whereas those of Kendall's $\tau_b$, which depends only on pairwise rankings, have widths of $0.21$--$0.40$. The two metrics answer different questions, count accuracy and ranking, but with test sets this small the evidence on count accuracy is considerably weaker than the evidence on ranking.

\subsubsection{Feature coefficient uncertainty}\label{sec-coef-stability}

Two covariates recur across configurations, ride-hailing dropoff density and a fatality-related HV crash share; the others vary with the training sample. \suppref{sec-appendix-coef} reports selected coefficients and conditional 95\% \pipeOne{} intervals. Log ride-hailing dropoff density, $\log(1+\text{dropoffs per km}^2)$, is selected in four of six configurations, with coefficients from $0.28$ to $0.46$. Conditional on the HV crash count, higher dropoff density is associated with a higher predicted AV count. This may reflect unobserved AV operating intensity rather than a causal effect of ride-hailing activity on AV crash propensity (\Cref{sec-limitations}).

Other selected variables describe HV crash severity, weather, intersections, and land use. A fatality-related HV crash share is selected with a negative coefficient in both temporal and both west-to-east tests (between $-41.0$ and $-29.5$); the alternative fatality-related measures are highly correlated. West-to-east models also select medical land-use share (negative) and severe-injury share (positive). The 2024 temporal model selects rain share (negative) and log intersection crash count (positive), whereas the 2025 model selects log fatality count (positive). East-to-west models include log fatality count (positive) and wet-road share (negative) in 2024, and industrial land-use share (positive) in 2025.

All reported non-intercept coefficient intervals exclude zero, but they condition on the selected features. Selection itself is unstable: the leading feature appears in $40.5\%$--$84\%$ of reweighted runs; rain share, the intersection term, and wet-road share appear in $34\%$--$43.5\%$; and the log fatality count in the 2025 temporal model appears in only $9\%$ (\suppref{sec-appendix-coef}). These intervals therefore do not incorporate selection uncertainty and should not be interpreted as evidence of individually robust or causal effects.

\section{Discussion}\label{sec-discussions}

The results demonstrate the value of leveraging HV crash records to predict the spatial distribution of AV crashes when direct AV observations are sparse. Last year's AV counts are the natural reference, but they exist only where AVs already operate, and their accuracy swings widely from year to year as AV activity shifts. The joint model is more stable: it predicts consistently across test years, clearly outperforms this reference when AV crash counts change sharply between years, and does so without requiring AV history in the zones it predicts, which is what the spatial holdouts test. Much of this predictive information comes from the shared HV baseline: the intercept-only joint model performs comparably to the selected-feature model in most configurations. Geographic covariates provide additional gains in some settings, particularly the 2025 temporal holdout, but their contribution is less consistent across spatial splits.

The model structure also limits what can be inferred about the geographic covariates. The model conditions on each zone-year's observed HV crash count, leaving the covariates to explain residual AV--HV differences. Some selected covariates, including land-use shares and ride-hailing density, do not vary over time within a zone. They can consequently capture persistent differences between zones already present in the temporal training set without representing relationships that generalize to unfamiliar zones. The residuals do show modest within-zone dependence: in the 2025 temporal experiment, lag-one correlations and intraclass correlations are $0.18$ and $0.11$ for the selected model, and $0.27$ and $0.20$ for the intercept-only model (\suppref{sec-appendix-bootstrap}). Such residual structure is consistent with persistent unmeasured heterogeneity, although it does not establish its cause.

The spatial experiments provide an initial assessment of the framework's potential for geographic transfer. By excluding AV crash observations from the target region during fitting, they reproduce an important feature of cross-city deployment: predictions must be generated without local AV training labels. The model maintains positive rank correlations between predicted and observed crashes across the spatial holdouts, although count accuracy varies across regions. The limited and inconsistent improvements from geographic covariates suggest that the shared HV baseline provides the more robust source of predictive information. While the experiments are conducted within a single city, they provide a useful proxy for evaluating the proposed transfer mechanism.

\subsection{Limitations}\label{sec-limitations}

\paragraph{Sparse outcomes and model selection.} Each holdout contains only $12$--$46$ AV crashes. A few zones determine much of the variation in count-based metrics, while the selected features and their coefficients depend on the training sample (\Cref{sec-metric-uncertainty,sec-coef-stability}). Reweighting analyses quantify this instability but cannot correct it. Furthermore, the coefficient intervals are conditional on feature selection and should not be interpreted as post-selection confidence intervals.

\paragraph{Spatial exposure and outcome definitions.} Annual AV mileage is included through $N_A(t)$, but zone-level AV mileage and trip counts are unavailable. A zone's predicted AV crashes therefore combine differences in AV activity with differences in crash occurrence conditional on that activity. The fitted coefficients do not identify per-mile AV crash risk or causal effects of neighborhood characteristics. AV and HV crash reporting also differ in scope (\Cref{sec-data-sources}), so the AV-to-HV multiplier is a relationship between the modeled recorded outcomes, not a direct fleet safety ratio.

\paragraph{Uncertain citywide AV mileage.} The DMV reports AV testing miles statewide. We estimate San Francisco mileage for each operator from its share of reported crashes in the city (\Cref{sec-data-sources}), implicitly assuming similar crash frequency per mile across locations. This attribution is particularly uncertain when operator-year crash counts are small and uses the observed outcome to estimate exposure. For 2025, allocating none or all of Waymo's driverless testing mileage to San Francisco changes the estimated total from $4.51$ million miles to $2.24$ or $6.12$ million; the 2025 temporal prediction changes from $64.4$ to $35.3$ or $86.6$ crashes (versus $46$ observed). The corresponding 2024 totals change from $37.0$ to $40.2$ or $38.4$ (versus $38$ observed). Aggregate calibration is therefore sensitive to mileage attribution, especially in 2025. Commercial driverless service is excluded because its mileage is not part of these testing reports; results should not be generalized to that deployment mode.

\paragraph{Time variation.} Apart from annual fleet-mileage offsets and observed covariates, the fitted AV--HV relationship is constant across years. Yet the citywide ratio of recorded crashes per mile varies between $10.7$ and $18.6$ over the study period and is lower in 2025 than in the pooled training data (\Cref{sec-results-rolling}). This may reflect shifts in deployment, reporting composition, or exposure estimation; these data cannot isolate the explanation. A time-varying relationship might improve calibration, but five annual observations give limited information for estimating its evolution.

\paragraph{Covariate age and spatial resolution.} Ride-hailing pickup and dropoff estimates come from a 2016 sample and are held fixed over 2021--2025 \citep{TNC}. Their coefficients may capture persistent urban characteristics rather than contemporaneous demand. Correlations among severity, road, and land-use variables further limit the interpretation of individual selected coefficients. Aggregating $981$ traffic analysis zones into $65$ contiguous superzones reduces sparsity but also changes the spatial support of the outcomes and covariates. Although this partition was fixed before evaluation, sensitivity to alternative partitions was not tested; the modifiable areal unit problem remains relevant \citep{Ziakopoulos2020}.

\paragraph{Scope of geographic validation.} The geographic holdouts exclude target-region AV outcomes from fitting, but both regions lie within San Francisco and share its traffic network, operators, regulations, and reporting systems. Cross-city predictive performance remains untested.

\subsection{Future directions}\label{sec-future}

The priority is more reliable AV exposure measurement, first with San Francisco-specific annual mileage and ideally with zone-level miles or trips. This would reduce dependence on crash-based attribution of statewide mileage and help separate where AVs operate from how frequently recorded crashes occur conditional on exposure. Comparable outcomes and exposure records for commercial driverless operations would also allow evaluation beyond testing.

A key application of our approach is predicting AV crashes in cities where AV observations are unavailable, by combining an AV-to-HV relationship learned elsewhere with local HV crash records. Validating this transfer mechanism requires independent city-level holdouts, evaluating both zone rankings and count calibration. Covariates more directly related to AV operating conditions---such as unprotected turns, construction, or curbside conflicts---may be more transferable than static proxies for urban intensity, but their value must be tested out of sample. Repeating the analysis under different spatial partitions would assess sensitivity to aggregation. With larger crash datasets, time-varying effects, dispersion beyond the Poisson assumption, and alternative count models could be evaluated more reliably. Disengagements or intervention events may be useful complementary outcomes, but their operator-dependent definitions and reporting warrant separate analysis rather than treating them as interchangeable with crashes.

\section{Conclusion}\label{sec-conclusion}

We develop a joint Poisson framework for predicting zone-level AV crash counts using human-driven vehicle (HV) crash records. The model allows a shared crash baseline to vary freely across zones and years and uses profile likelihood to eliminate these nuisance parameters, yielding a convex optimization problem for the AV-to-HV coefficient vector. We complement this formulation with bootstrap procedures that quantify uncertainty in expected crash counts, realized counts, and predictive performance. Together, these methods address the challenges of prediction and uncertainty quantification when AV crash observations are sparse.

In San Francisco AV testing data, the shared HV baseline provides substantial out-of-sample predictive information. In temporal holdouts, the joint model achieves $R^2=0.56$ and $0.72$ in 2024 and 2025, compared with $-0.38$ and $0.50$ for the previous-year AV-count baseline. Additional zone characteristics provide smaller and less consistent improvements over the intercept-only joint model. In spatial holdouts, predicted and observed AV crash counts remain positively rank-correlated even when AV observations from the target region are excluded from fitting, demonstrating the model's ability to extrapolate within the city.

These findings establish the value of leveraging HV crash records for spatial AV crash prediction. More broadly, the model is designed to transfer the AV-to-HV relationship learned in a source city to a target city using its HV crash baseline, without requiring target-city AV crash observations. Our spatial holdouts provide a proxy for evaluating this transfer mechanism. Future work will assess its generalization across cities as more geographically detailed AV crash and exposure data become available.

% Checklist: separate section titled "Data availability", at the end of the
% main text, immediately before the references.
\section*{Data availability}
All data analyzed in this study are publicly available; the individual sources, with links, are listed in \Cref{sec-data}. The code that reproduces the analysis is available at \url{https://github.com/nathanweill/Self-Driving-Car-Crash-Prediction}.

\bibliography{bib_final}

\section*{Acknowledgements}

The research is supported by NSF grants DMS-2515679, DMS-2529292, and a Data Science Institute seed grant SF-181 at Columbia University.

The authors used large language models (Claude, Anthropic; Cursor) to improve the language of the manuscript and to help write and debug some parts of the analysis code; the authors reviewed all such output and take full responsibility for the content.

\section*{Author contributions statement}

% Must include all authors, identified by initials, for example:
% A.A. conceived the experiment(s),  A.A. and B.A. conducted the experiment(s), C.A. and D.A. analysed the results.  All authors reviewed the manuscript.

Conceptualization: K.W., X.D.\ and C.H. Methodology and experiment design: C.H., N.W.\ and K.W. Data curation: C.H., N.W.\ and B.F. Implementation and visualization: C.H., N.W.\ and B.F. Analysis and interpretation: C.H., N.W., B.F., K.W.\ and X.D. Writing (original draft): C.H., N.W.\ and B.F. Writing (review and editing): K.W.\ and X.D. Supervision: K.W.\ and X.D. Funding acquisition: K.W.\ and X.D. All authors reviewed the manuscript.

% \section*{Additional information}

% To include, in this order: \textbf{Accession codes} (where applicable); \textbf{Competing interests} (mandatory statement). 

% The corresponding author is responsible for submitting a \href{http://www.nature.com/srep/policies/index.html#competing}{competing interests statement} on behalf of all authors of the paper. This statement must be included in the submitted article file.

\section*{Competing interests}

The authors declare no competing interests.

% Checklist: legends for the main figures and tables go at the end of the
% manuscript, after the references.  See macros_SR.tex; \SRlegendsatendfalse
% there puts the captions back under the floats for a readable working copy.
\printfigurelegends
\printtablelegends

\newpage
\appendix
% Appendix sections are titled "Appendix A ...", "Appendix B ...".
\makeatletter
\renewcommand{\@seccntformat}[1]{%
  \ifnum\pdfstrcmp{#1}{section}=0 Appendix~\csname the#1\endcsname\quad
  \else\csname the#1\endcsname\quad\fi}
\makeatother

\begin{center}
{\LARGE\bfseries Appendix}
\end{center}
\vspace{1em}

% From here on, entries appear in the table of contents.
\addtocontents{toc}{\protect\setcounter{tocdepth}{2}}
\setcounter{tocdepth}{2}
\makeatletter
\renewcommand*\l@section{\@dottedtocline{1}{0em}{2.3em}}
\renewcommand*\l@subsection{\@dottedtocline{2}{2.3em}{3.2em}}
\makeatother
\tableofcontents
\clearpage

%\section{Additional Details on Statistical Model}

\section{Proof of \mainref{Proposition}{lem-profile-likelihood}}\label{sec-appendix-profile-proof}

Profiling the nonnegative baseline parameter separately for each zone-year gives
\[
L(\beta) = \sum_{(i,t)\in\cD} \min_{\lambda\ge 0} \left[ \ell\Big( \lambda \cdot N_{H}(t) \, , ~ n_{H}(i,t) \Big) +  \ell\Big( \lambda \cdot N_{A}(t) \cdot e^{\beta^\top x(i,t)} \, , ~ n_{A}(i,t) \Big)\right].
\]
For $\theta_1,\theta_2>0$ and nonnegative counts $z_1,z_2$, the inner minimizer is $\widehat\lambda=(z_1+z_2)/(\theta_1+\theta_2)$. If both counts vanish, the minimum occurs at the boundary $\widehat\lambda=0$. With $0\log 0=0$, the profiled value is
\begin{align*}
\min_{\lambda} \big[ \ell(\lambda\cdot \theta_1,z_1) + \ell(\lambda\cdot\theta_2,z_2) \big]
&=
\min_{\lambda\ge 0}\big[ (\theta_1+\theta_2)\lambda - (z_1+z_2)\log \lambda \big] - (z_1\log\theta_1 + z_2\log\theta_2) \\
&=
(z_1+z_2) \log (\theta_1+\theta_2) - (z_1\log\theta_1 + z_2\log\theta_2) + C_0,
\end{align*}
where $C_0$ is a constant that does not depend on $\theta_1$ and $\theta_2$. Thus,
\begin{align*}
L(\beta)
&= 
\sum_{(i,t)\in\cD} \left[ \left(n_{A}(i,t) + n_{H}(i,t) \right) \log\left( N_{H}(t) + N_{A}(t) \cdot e^{\beta^\top x(i,t)}  \right) 
-
n_{A}(i,t) \log \left( N_{A}(t) \cdot e^{\beta^\top x(i,t)}  \right) \right] + C_1 \\
&=
\sum_{(i,t)\in\cD} \left[ \left(n_{A}(i,t) + n_{H}(i,t) \right) \log\left( N_{H}(t) + N_{A}(t) \cdot e^{\beta^\top x(i,t)}  \right)
-
n_{A}(i,t) \cdot \beta^\top x(i,t) \right] + C_2,
\end{align*}
where $C_1$ and $C_2$ are constants that do not depend on $\beta$. Each summand is a nonnegative multiple of a log-sum-exp function minus a linear term, hence the profiled objective is convex in $\beta$. Convexity does not, by itself, guarantee a unique minimizer.

\section{Construction of the superzones}\label{sec-appendix-superzones}

Each of the $981$ TAZs is described by the three time-invariant descriptors of the main text (Section~\ref{main:sec-taz-descriptors}) and by the projected coordinates of an interior representative point. Two TAZs are treated as adjacent if their polygons intersect after each is dilated by a $5$\,m buffer, a tolerance that absorbs slivers and gaps along nominally shared boundaries in the TAZ shapefile; only adjacent clusters are eligible to merge, which keeps the superzones contiguous.

The five variables are standardized over all $981$ TAZs, $\tilde{x}_j = (x_j - \hat{\mu}_j)/\hat{\sigma}_j$. Appending the coordinates discourages clusters from chaining into long trails of TAZs, and standardizing them gives each spatial axis the same weight as each descriptor. Starting from one cluster per TAZ, each step merges the eligible pair of clusters with the smallest Ward merge cost \citep{Ward63}
\[
\Delta(a,b) = \frac{n_a n_b}{n_a + n_b}\,\big\|\bar{\mathbf{x}}_a - \bar{\mathbf{x}}_b\big\|^2,
\]
where $n_a$ is the number of TAZs in cluster $a$ and $\bar{\mathbf{x}}_a$ their mean standardized vector, until $70$ clusters remain. The TAZ polygons are then dissolved by cluster, and only the clusters of the largest connected component of the cluster adjacency graph (clusters within $1$\,m of each other being adjacent) are kept; the others are small islands of the San Francisco TAZ layer, and their TAZs are removed from the panel. This leaves the $65$ superzones of the main text.

\section{Complete list of the features}\label{sec-appendix-data}

The tables below list all the features constructed before screening.

\begin{longtable}{@{}
  >{\raggedright\arraybackslash}p{0.34\textwidth}
  >{\raggedright\arraybackslash}p{0.20\textwidth}
  >{\raggedright\arraybackslash}p{0.38\textwidth}
@{}}
\caption{Covariates constructed before screening.}
\label{tab:features-before-screening}\\
\toprule
Feature & Name & Definition \\
\midrule
\endfirsthead
\toprule
Feature & Name & Definition \\
\midrule
\endhead
\bottomrule
\endfoot

\multicolumn{3}{@{}l}{\textit{Land use}}\\
\texttt{res\_\allowbreak{}share} & Residential share & Residential floor area divided by residential plus non-residential floor area. \\
\texttt{cie\_\allowbreak{}share} & Institutional share & Cultural, institutional, and educational floor area, divided by the same total. \\
\texttt{med\_\allowbreak{}share} & Medical share & Medical floor area, divided by the same total. \\
\texttt{mips\_\allowbreak{}share} & Office share & Management, information, and professional-services floor area, divided by the same total. \\
\texttt{retail\_\allowbreak{}share} & Retail share & Retail floor area, divided by the same total. \\
\texttt{pdr\_\allowbreak{}share} & Industrial share & Production, distribution, and repair floor area, divided by the same total. \\
\texttt{intersection\_\allowbreak{}density\_\allowbreak{}mean} & Intersection density & Mean parcel-level intersection density over land-use parcels that intersect the zone. \\
\midrule
\multicolumn{3}{@{}l}{\textit{Ride-hailing demand}}\\
\texttt{uber\_\allowbreak{}pickups\_\allowbreak{}mean\_\allowbreak{}per\_\allowbreak{}km2} & Pickup density & Sum, over TAZs in the zone, of each TAZ's mean Uber pickups, divided by zone area in km$^2$. \\
\texttt{uber\_\allowbreak{}dropoffs\_\allowbreak{}mean\_\allowbreak{}per\_\allowbreak{}km2} & Dropoff density & Same construction for Uber dropoffs. \\
\texttt{uber\_\allowbreak{}total\_\allowbreak{}mean\_\allowbreak{}per\_\allowbreak{}km2} & Pickup and dropoff density & Sum of the pickup and dropoff densities. \\
\midrule
\multicolumn{3}{@{}l}{\textit{Human-vehicle crash composition}}\\
\texttt{day\_\allowbreak{}share} & Daytime share & Share of crashes from 07:00 through 18:59. \\
\texttt{dawn\_\allowbreak{}dusk\_\allowbreak{}share} & Early-morning share & Share of crashes from 05:00 through 06:59. \\
\texttt{lighting\_\allowbreak{}daylight\_\allowbreak{}share} & Daylight share & Share of crashes reported in daylight. \\
\texttt{lighting\_\allowbreak{}dusk\_\allowbreak{}dawn\_\allowbreak{}share} & Dusk or dawn share & Share of crashes reported at dusk or dawn. \\
\texttt{lighting\_\allowbreak{}dark\_\allowbreak{}street\_\allowbreak{}lights\_\allowbreak{}share} & Dark, with street lights & Share of crashes reported in darkness with street lights. \\
\texttt{lighting\_\allowbreak{}dark\_\allowbreak{}no\_\allowbreak{}street\_\allowbreak{}lights\_\allowbreak{}share} & Dark, without street lights & Share of crashes reported in darkness without street lights. \\
\texttt{weather1\_\allowbreak{}clear\_\allowbreak{}share} & Clear-weather share & Share of crashes reported in clear weather. \\
\texttt{weather1\_\allowbreak{}cloudy\_\allowbreak{}share} & Cloudy-weather share & Share of crashes reported in cloudy weather. \\
\texttt{weather1\_\allowbreak{}raining\_\allowbreak{}share} & Rain share & Share of crashes reported in rain. \\
\texttt{weather1\_\allowbreak{}fog\_\allowbreak{}visibility\_\allowbreak{}share} & Fog share & Share of crashes reported in fog or reduced visibility. \\
\texttt{weather1\_\allowbreak{}other\_\allowbreak{}share} & Other-weather share & Share of crashes reported in another weather condition. \\
\texttt{road\_\allowbreak{}surface\_\allowbreak{}dry\_\allowbreak{}share} & Dry-road share & Share of crashes on a dry road surface. \\
\texttt{road\_\allowbreak{}surface\_\allowbreak{}wet\_\allowbreak{}share} & Wet-road share & Share of crashes on a wet road surface. \\
\texttt{road\_\allowbreak{}surface\_\allowbreak{}snow\_\allowbreak{}ice\_\allowbreak{}share} & Snow or ice share & Share of crashes on snow or ice. \\
\texttt{road\_\allowbreak{}surface\_\allowbreak{}slippery\_\allowbreak{}share} & Slippery-road share & Share of crashes on a slippery surface other than snow or ice. \\
\texttt{road\_\allowbreak{}surface\_\allowbreak{}other\_\allowbreak{}share} & Other-surface share & Share of crashes on another road surface. \\
\texttt{at\_\allowbreak{}intersection\_\allowbreak{}share} & Intersection share & Share of crashes reported at an intersection. \\
\texttt{ped\_\allowbreak{}accident\_\allowbreak{}share} & Pedestrian share & Share of crashes involving a pedestrian. \\
\texttt{bike\_\allowbreak{}accident\_\allowbreak{}share} & Bicycle share & Share of crashes involving a bicycle. \\
\texttt{weekend\_\allowbreak{}share} & Weekend share & Share of crashes on Saturday or Sunday. \\
\midrule
\multicolumn{3}{@{}l}{\textit{Human-vehicle severity}}\\
\texttt{n\_\allowbreak{}fatal\_\allowbreak{}crashes} & Fatal-crash count & Number of fatal human-vehicle crashes. \\
\texttt{fatal\_\allowbreak{}crash\_\allowbreak{}share} & Fatal-crash share & Fatal crashes divided by all human-vehicle crashes. \\
\texttt{total\_\allowbreak{}killed} & Fatality count & Total number of people killed. \\
\texttt{avg\_\allowbreak{}killed\_\allowbreak{}per\_\allowbreak{}crash} & Fatalities per crash & People killed divided by the number of human-vehicle crashes. \\
\texttt{collision\_\allowbreak{}severity\_\allowbreak{}fatal\_\allowbreak{}share} & Fatal-severity share & Share of crashes coded as fatal. \\
\texttt{collision\_\allowbreak{}severity\_\allowbreak{}severe\_\allowbreak{}injury\_\allowbreak{}share} & Severe-injury share & Share of crashes coded as severe injury. \\
\texttt{collision\_\allowbreak{}severity\_\allowbreak{}other\_\allowbreak{}injury\_\allowbreak{}share} & Other-injury share & Share of crashes coded as a visible, non-severe injury. \\
\texttt{collision\_\allowbreak{}severity\_\allowbreak{}pain\_\allowbreak{}share} & Complaint-of-pain share & Share of crashes whose most severe injury is a complaint of pain (TIMS contains no property-damage-only crashes). \\
\midrule
\multicolumn{3}{@{}l}{\textit{Interactions}}\\
\texttt{hv\_\allowbreak{}x\_\allowbreak{}intersection\_\allowbreak{}share} & Crash count $\times$ intersection share & Product of the human-vehicle crash count and the intersection share. \\
\texttt{night\_\allowbreak{}x\_\allowbreak{}dark\_\allowbreak{}streetlights} & Night $\times$ lit darkness & Product of the nighttime crash share and the share reported in darkness with street lights. \\
\texttt{night\_\allowbreak{}x\_\allowbreak{}dark\_\allowbreak{}no\_\allowbreak{}lights} & Night $\times$ unlit darkness & Product of the nighttime crash share and the share reported in darkness without street lights. \\
\end{longtable}

\begin{longtable}{@{}
  >{\raggedright\arraybackslash}p{0.34\textwidth}
  >{\raggedright\arraybackslash}p{0.20\textwidth}
  >{\raggedright\arraybackslash}p{0.38\textwidth}
@{}}
\caption{Street View consensus covariates, using length weights.}
\label{tab:vlm-features}\\
\toprule
Feature & Name & Definition \\
\midrule
\endfirsthead
\toprule
Feature & Name & Definition \\
\midrule
\endhead
\bottomrule
\endfoot

\texttt{lanes\_\allowbreak{}len\_\allowbreak{}weighted\_\allowbreak{}mean} & Length-weighted lane count & Lane count averaged with weights equal to segment length. \\
\texttt{bus\_\allowbreak{}lane\_\allowbreak{}len\_\allowbreak{}share} & Bus-lane length share & Length share of segments labeled as having a bus lane. \\
\texttt{bike\_\allowbreak{}lane\_\allowbreak{}len\_\allowbreak{}share} & Bike-lane length share & Length share of segments labeled as having a bike lane. \\
\texttt{crosswalk\_\allowbreak{}len\_\allowbreak{}share} & Crosswalk length share & Length share of segments labeled as having a crosswalk. \\
\texttt{street\_\allowbreak{}parking\_\allowbreak{}len\_\allowbreak{}share} & Street-parking length share & Length share of segments labeled as having street parking. \\
\texttt{median\_\allowbreak{}sep\_\allowbreak{}len\_\allowbreak{}share} & Median-separation length share & Length share of segments labeled as having a median separation. \\
\texttt{pavement\_\allowbreak{}asphalt\_\allowbreak{}len\_\allowbreak{}share} & Asphalt length share & Length share labeled asphalt. \\
\texttt{pavement\_\allowbreak{}concrete\_\allowbreak{}len\_\allowbreak{}share} & Concrete length share & Length share labeled concrete. \\
\texttt{pavement\_\allowbreak{}cobblestone\_\allowbreak{}len\_\allowbreak{}share} & Cobblestone length share & Length share labeled cobblestone. \\
\texttt{land\_\allowbreak{}use\_\allowbreak{}mixed\_\allowbreak{}use\_\allowbreak{}len\_\allowbreak{}share} & Mixed-use length share & Length share labeled mixed-use. Not in the parcel land-use categories. \\
\texttt{land\_\allowbreak{}use\_\allowbreak{}park\_\allowbreak{}len\_\allowbreak{}share} & Park length share & Length share labeled park. Not in the parcel land-use categories. \\
\texttt{road\_\allowbreak{}slope\_\allowbreak{}flat\_\allowbreak{}len\_\allowbreak{}share} & Flat length share & Length share labeled flat. \\
\texttt{road\_\allowbreak{}slope\_\allowbreak{}slight\_\allowbreak{}len\_\allowbreak{}share} & Slight-slope length share & Length share labeled slight slope. \\
\texttt{road\_\allowbreak{}slope\_\allowbreak{}moderate\_\allowbreak{}len\_\allowbreak{}share} & Moderate-slope length share & Length share labeled moderate slope. \\
\texttt{road\_\allowbreak{}slope\_\allowbreak{}steep\_\allowbreak{}len\_\allowbreak{}share} & Steep length share & Length share labeled steep. \\
\midrule
\multicolumn{3}{@{}l}{\textit{Interactions with human-vehicle crash shares}}\\
\texttt{bus\_\allowbreak{}len\_\allowbreak{}x\_\allowbreak{}intersection\_\allowbreak{}share} & Bus-lane length $\times$ intersection & Product of the bus-lane length share and the intersection crash share. \\
\texttt{ped\_\allowbreak{}x\_\allowbreak{}crosswalk\_\allowbreak{}len\_\allowbreak{}share} & Pedestrian $\times$ crosswalk length & Product of the pedestrian crash share and the crosswalk length share. \\
\texttt{bike\_\allowbreak{}x\_\allowbreak{}bikelane\_\allowbreak{}len\_\allowbreak{}share} & Bicycle $\times$ bike-lane length & Product of the bicycle crash share and the bike-lane length share. \\
\end{longtable}

\subsection{Feature preprocessing and transformations}\label{sec-appendix-preprocessing}

This subsection specifies every operation applied to the features of \Cref{tab:features-before-screening} between the construction of the panel and the fit of the model. Fix a configuration (a test year and, for spatial holdouts, a training region). Let $\mathcal{U}$ be the set of zones of the training region ($K_0=65$ zones in temporal holdouts, $36$ western or $29$ eastern zones in spatial holdouts), let $\mathcal{T}_0$ be the years of the initial training window and $\mathcal{T}$ those of the full training window (main text, Section~\ref{main:sec-holdout-experiments}). To avoid using information from the evaluation period to construct the candidate pool, Steps 1--5 use only the covariates of the zone-years $\mathcal{U}\times\mathcal{T}_0$, never AV or HV crash counts. Step 6 uses the zone-years $\mathcal{U}\times\mathcal{T}$, including the crash counts. The transformation chosen in Step 4 is applied to all zone-years, including those of the test year and the test region.

\paragraph{Step 1: candidate variables.} The candidates are the variables of \Cref{tab:features-before-screening}. The Street View covariates of \Cref{tab:vlm-features} are not candidates in the main model (see \Cref{sec-appendix-vlm} for the comparison with them included). In zone-years without any HV crash, every HV-crash composition and severity share is set to $0$.

\paragraph{Step 2: removal of the Uber total.} The pickup-plus-dropoff density equals the sum of the pickup and dropoff densities exactly (the largest absolute difference over all zone-years is $2.3\times10^{-13}$), so the three coefficients are not identifiable together. The pickup-plus-dropoff density is removed.

\paragraph{Step 3: screening.} For each candidate $j$ and zone $u\in\mathcal{U}$, let $\bar{x}_j(u)=|\mathcal{T}_0|^{-1}\sum_{t\in\mathcal{T}_0}x_j(u,t)$. The candidate is retained if (a) $|\bar x_j(u)|>10^{-12}$ for at least $\max(8,\,0.1\,K_0)$ zones; (b) the standard deviation of $\{\bar x_j(u)\}_{u\in\mathcal U}$ (population formula) is at least $10^{-12}$; and (c) if every $\bar x_j(u)$ equals $0$ or $1$, neither value is taken by more than $90\%$ of the zones.

\paragraph{Step 4: logarithmic transformation.} A retained candidate $x_j$ is replaced by $\log(1+x_j)$ (natural logarithm) if
\[
\min_{(u,t)\in\mathcal U\times\mathcal T_0}x_j(u,t)\ge 0\qquad\text{and}\qquad\max_{(u,t)\in\mathcal U\times\mathcal T_0}x_j(u,t)>1 .
\] Shares, which lie in $[0,1]$, and products of two shares are therefore never transformed. In all six configurations, the transformed variables are the Uber pickup density, the Uber dropoff density, the intersection density, the product of the HV crash count and the intersection share, the fatal-crash count and the fatality count. In the tables, a transformed variable is written $\log(1+\cdot)$ or marked with $^{\ell}$.

\paragraph{Step 5: correlation pruning.} Let $C$ be the matrix of absolute Pearson correlations between the transformed candidates, computed over the zone-years $\mathcal U\times\mathcal T_0$, with zeros on the diagonal. Let $(j,k)$ be the pair of candidates with the largest entry of $C$ among the candidates still in the pool. If $C_{jk}\le 0.9$, pruning stops. Otherwise, the member of the pair with the larger mean absolute correlation with all candidates still in the pool (the row mean of $C$ restricted to these candidates) is removed, with ties broken by removing the alphabetically later name, and the step is repeated. \Cref{tab:preprocessing} lists the removed variables.

\paragraph{Step 6: forward selection.} Forward selection with the BIC is run on the zone-years $\mathcal U\times\mathcal T$ (main text, Section~\ref{main:sec-feature-model-selection}). The product terms of \Cref{tab:features-before-screening} generally follow the strong-heredity rule: a product of two variables is eligible only once both factors have been selected. The two products involving the nighttime share are therefore never eligible, since the nighttime share itself is not a candidate. An exception is the transformed HV-crash-count--intersection-share product, which is treated as an ordinary candidate after its log transformation in Step 4. This exception distinguishes this constructed predictor from the other interaction candidates. \Cref{tab:bic-path} reports the accepted steps of the selection in each configuration.

\paragraph{Choice of the selection method.} The AV outcome is too sparse to tune a penalty on held-out data: there are $38$ to $80$ AV crashes per year across $65$ zones, and $68\%$ of zone-years have none (\Cref{sec-appendix-sparsity}). This has three consequences. First, so few events can support only a handful of predictors \citep{peduzzi1996}, and forward selection searches over such small models directly. Second, penalized-path methods such as the lasso and the elastic net \citep{zou2005regularization} need a penalty level chosen on held-out data, either a validation year or cross-validation folds. With tens of crashes per held-out year, the held-out likelihood is a very noisy function of the penalty, and a penalty tuned for prediction accuracy tends to make the lasso select too many variables \citep{leng2006note,meinshausen2006}. BIC needs no held-out data, so all training years are used for estimation, and it is consistent for model selection in exponential-family regression: when the data-generating model is among the candidates, the probability that BIC selects it tends to one \citep{haughton1988,shao1997}; forward selection guided by BIC also has screening guarantees in high-dimensional linear regression \citep{wang2009forward}. Third, the unpenalized fit keeps the coefficients on the scale of the features instead of shrinking them toward zero. No selection method is best in all settings, however: the relative performance of forward stepwise selection, best-subset selection and the lasso depends on the signal-to-noise ratio \citep{hastie2020best}.

\begin{table}[H]
\centering
\caption{Feature pool in each configuration. ``Rows'' is the number of zone-years in $\mathcal U\times\mathcal T_0$ used for Steps 3--5. ``Screened'' is the number of candidates after Steps 1--3, and ``Final'' the number entering forward selection. The last column lists the variables removed in Step 5, with, in parentheses, their largest absolute correlation with a variable that remains in the pool. $^{\ell}$: log-transformed in Step 4.}
\label{tab:preprocessing}
\small
\begin{tabular}{@{}l l c c c >{\raggedright\arraybackslash}p{0.47\textwidth}@{}}
\toprule
Setting & $\mathcal T_0$ & Rows & Screened & Final & Removed in Step 5 \\
\midrule
%%BEGIN TAB:tab_preproc (generated by make_tables.py; do not edit by hand)
Temporal 2024 & 2021, 2022 & $130$ & $36$ & $30$ & \texttt{avg\_killed\_per\_crash} ($1.000$), \texttt{fatal\_crash\_share} ($1.000$), \texttt{lighting\_dark\_no\_street\_lights\_share} ($0.937$), \texttt{n\_fatal\_crashes}$^{\ell}$ ($0.998$), \texttt{road\_surface\_dry\_share} ($0.964$), \texttt{uber\_pickups\_mean\_per\_km2}$^{\ell}$ ($0.996$) \\
Temporal 2025 & 2021, 2022, 2023 & $195$ & $38$ & $31$ & \texttt{avg\_killed\_per\_crash} ($1.000$), \texttt{day\_share} ($0.914$), \texttt{fatal\_crash\_share} ($1.000$), \texttt{lighting\_dark\_no\_street\_lights\_share} ($0.928$), \texttt{n\_fatal\_crashes}$^{\ell}$ ($0.999$), \texttt{road\_surface\_dry\_share} ($0.915$), \texttt{uber\_pickups\_mean\_per\_km2}$^{\ell}$ ($0.996$) \\
West$\to$East 2024 & 2021, 2022 & $72$ & $36$ & $30$ & \texttt{avg\_killed\_per\_crash} ($1.000$), \texttt{collision\_severity\_fatal\_share} ($1.000$), \texttt{lighting\_dark\_no\_street\_lights\_share} ($0.977$), \texttt{road\_surface\_dry\_share} ($0.967$), \texttt{total\_killed}$^{\ell}$ ($1.000$), \texttt{uber\_dropoffs\_mean\_per\_km2}$^{\ell}$ ($0.999$) \\
West$\to$East 2025 & 2021, 2022, 2023 & $108$ & $36$ & $29$ & \texttt{collision\_severity\_fatal\_share} ($1.000$), \texttt{fatal\_crash\_share} ($1.000$), \texttt{lighting\_dark\_no\_street\_lights\_share} ($0.982$), \texttt{road\_surface\_dry\_share} ($0.976$), \texttt{total\_killed}$^{\ell}$ ($1.000$), \texttt{uber\_dropoffs\_mean\_per\_km2}$^{\ell}$ ($0.999$), \texttt{weather1\_raining\_share} ($0.928$) \\
East$\to$West 2024 & 2021, 2022 & $58$ & $36$ & $28$ & \texttt{avg\_killed\_per\_crash} ($1.000$), \texttt{fatal\_crash\_share} ($1.000$), \texttt{lighting\_dark\_no\_street\_lights\_share} ($0.934$), \texttt{lighting\_dark\_street\_lights\_share} ($0.901$), \texttt{lighting\_daylight\_share} ($0.951$), \texttt{n\_fatal\_crashes}$^{\ell}$ ($0.997$), \texttt{road\_surface\_dry\_share} ($0.959$), \texttt{uber\_pickups\_mean\_per\_km2}$^{\ell}$ ($0.994$) \\
East$\to$West 2025 & 2021, 2022, 2023 & $87$ & $36$ & $30$ & \texttt{avg\_killed\_per\_crash} ($1.000$), \texttt{fatal\_crash\_share} ($1.000$), \texttt{lighting\_dark\_no\_street\_lights\_share} ($0.923$), \texttt{lighting\_daylight\_share} ($0.951$), \texttt{n\_fatal\_crashes}$^{\ell}$ ($0.998$), \texttt{uber\_pickups\_mean\_per\_km2}$^{\ell}$ ($0.994$) \\
%%END TAB:tab_preproc
\bottomrule
\end{tabular}
\end{table}

\begin{table}[H]
\centering
\caption{Accepted steps of the forward selection. $n$ is the number of zone-years of the full training window (training region only for spatial holdouts), ``Parameters'' the number of coefficients including the intercept, and $\Delta\mathrm{BIC}$ the change of the criterion \eqref{main:eqn-bic} of the main text when the feature is added. Selection stops when no remaining candidate lowers the BIC.}
\label{tab:bic-path}
\small
\begin{tabular}{l c l c c}
\toprule
Setting & $n$ & Step & Parameters & $\Delta\mathrm{BIC}$ \\
\midrule
%%BEGIN TAB:tab_bic_trace (generated by make_tables.py; do not edit by hand)
Temporal 2024 & $195$ & Null (intercept only) & $1$ &  \\
 &  & + $\log(1+{}$Dropoff density$)$ & $2$ & $-14.79$ \\
 &  & + Fatal-severity share & $3$ & $-4.25$ \\
 &  & + Rain share & $4$ & $-1.12$ \\
 &  & + $\log(1+{}$HV crashes$\times$intersection share$)$ & $5$ & $-0.46$ \\
\hline
Temporal 2025 & $260$ & Null (intercept only) & $1$ &  \\
 &  & + $\log(1+{}$Dropoff density$)$ & $2$ & $-16.46$ \\
 &  & + Fatal-severity share & $3$ & $-3.77$ \\
 &  & + $\log(1+{}$Fatality count$)$ & $4$ & $-0.20$ \\
\hline
West$\to$East 2024 & $108$ & Null (intercept only) & $1$ &  \\
 &  & + Fatal-crash share & $2$ & $-7.67$ \\
 &  & + Severe-injury share & $3$ & $-1.89$ \\
 &  & + Medical share & $4$ & $-2.50$ \\
\hline
West$\to$East 2025 & $144$ & Null (intercept only) & $1$ &  \\
 &  & + Fatalities per crash & $2$ & $-9.24$ \\
 &  & + Medical share & $3$ & $-2.98$ \\
 &  & + Severe-injury share & $4$ & $-2.95$ \\
\hline
East$\to$West 2024 & $87$ & Null (intercept only) & $1$ &  \\
 &  & + $\log(1+{}$Dropoff density$)$ & $2$ & $-12.08$ \\
 &  & + Wet-road share & $3$ & $-2.39$ \\
 &  & + $\log(1+{}$Fatality count$)$ & $4$ & $-0.53$ \\
\hline
East$\to$West 2025 & $116$ & Null (intercept only) & $1$ &  \\
 &  & + $\log(1+{}$Dropoff density$)$ & $2$ & $-12.11$ \\
 &  & + Industrial share & $3$ & $-4.86$ \\
%%END TAB:tab_bic_trace
\bottomrule
\end{tabular}
\end{table}

\section{Sparsity of the AV crash data}\label{sec-appendix-sparsity}

\Cref{tab:sparsity} summarizes the AV and HV crash counts of the modeling panel ($65$ superzones, 2021--2025). Over the five years there are $276$ AV crashes in $325$ zone-years, and $220$ zone-years ($67.7\%$) have no AV crash. In any year, at most $27$ of the $65$ zones record an AV crash. The counts are also concentrated: a single zone records up to $19$ crashes in a year. The HV record is much denser, with $3{,}017$ to $3{,}300$ crashes per year and $15{,}717$ crashes in total, about $57$ times as many as AV crashes. The AV crashes are unevenly split between the two regions of the spatial holdouts: the $36$ western zones record only $12$ and $14$ AV crashes in 2024 and 2025, the test totals of the east-to-west holdouts. With so few events, the out-of-sample metrics of these configurations are very variable, as the \pipeFour{} intervals show. The last column gives the citywide ratio of the AV and HV crash rates per vehicle mile, which varies between $10.7$ and $18.6$ and is lowest in 2023 and 2025 (main text, Section~\ref{main:sec-results-rolling}).

\begin{table}[H]
\centering
\caption{Sparsity of the AV crash counts in the $65$-zone panel. ``Zones with $0$'' and ``Zones with $\ge1$'' count the zones with no AV crash and with at least one AV crash in the year; ``Max'' is the largest count in a single zone. $N_A$ and $N_H$ are the annual AV and HV fleet mileages (million vehicle miles); $N_A$ is the AV testing mileage attributed to San Francisco (main text, Section~\ref{main:sec-data-sources})}. ``Rate ratio'' is $\big(\sum_i n_A(i,t)/N_A(t)\big)\big/\big(\sum_i n_H(i,t)/N_H(t)\big)$.
\label{tab:sparsity}
\resizebox{\textwidth}{!}{%
\begin{tabular}{l c c c c c c c c c c}
\toprule
 & \multicolumn{7}{c}{AV crashes} & & & \\
\cmidrule(lr){2-8}
Year & Total & Zones with $0$ & Zones with $\ge 1$ & Max & East ($29$ zones) & West ($36$ zones) & HV crashes & $N_A$ & $N_H$ & Rate ratio \\
\midrule
%%BEGIN TAB:tab_sparsity (generated by make_tables.py; do not edit by hand)
2021 & $46$ & $45$ & $20$ & $6$ & $14$ & $32$ & $3017$ & $3.34$ & $3158.9$ & $14.4$ \\
2022 & $80$ & $43$ & $22$ & $16$ & $33$ & $47$ & $3091$ & $4.86$ & $3487.5$ & $18.6$ \\
2023 & $66$ & $38$ & $27$ & $10$ & $28$ & $38$ & $3044$ & $6.97$ & $3425.5$ & $10.7$ \\
2024 & $38$ & $47$ & $18$ & $7$ & $26$ & $12$ & $3265$ & $2.95$ & $3307.7$ & $13.0$ \\
2025 & $46$ & $47$ & $18$ & $19$ & $32$ & $14$ & $3300$ & $4.51$ & $3465.8$ & $10.7$ \\
%%END TAB:tab_sparsity
\bottomrule
\end{tabular}}
\end{table}

\begin{figure}[H]
\centering
\includegraphics[width=\textwidth]{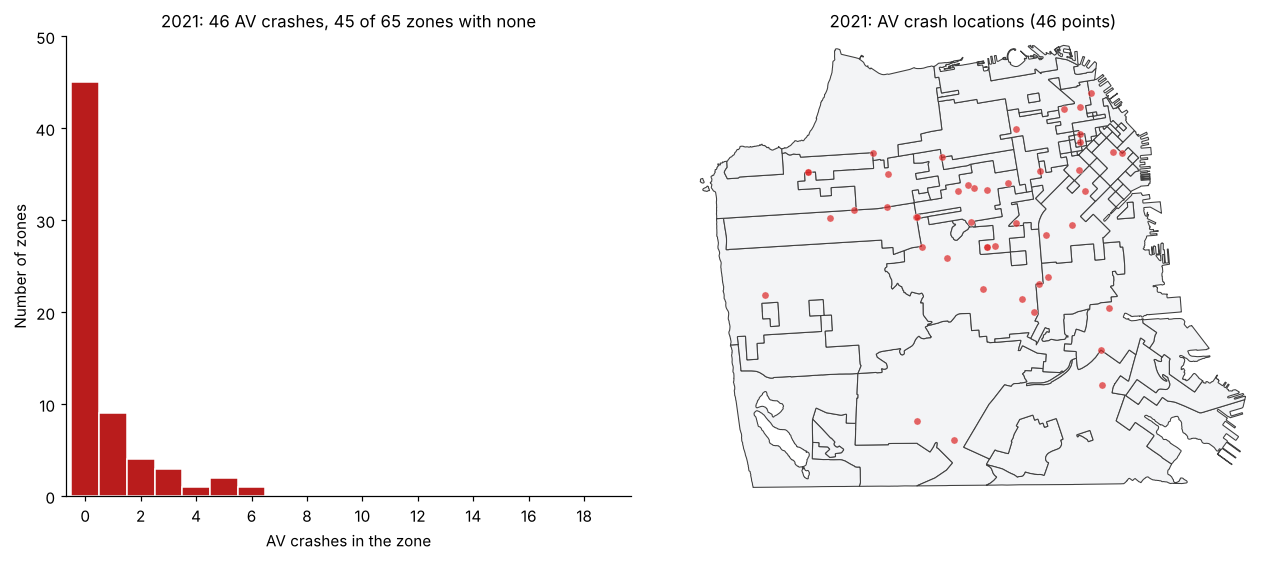}
\caption{AV crashes in 2021. Left: number of superzones by number of AV crashes in the zone. Right: superzone boundaries and the reported locations of the 46 AV crashes of the year (red dots; crashes at the same location overlap).}
\label{fig:sparsity-2021}
\end{figure}

\begin{figure}[H]
\centering
\includegraphics[width=\textwidth]{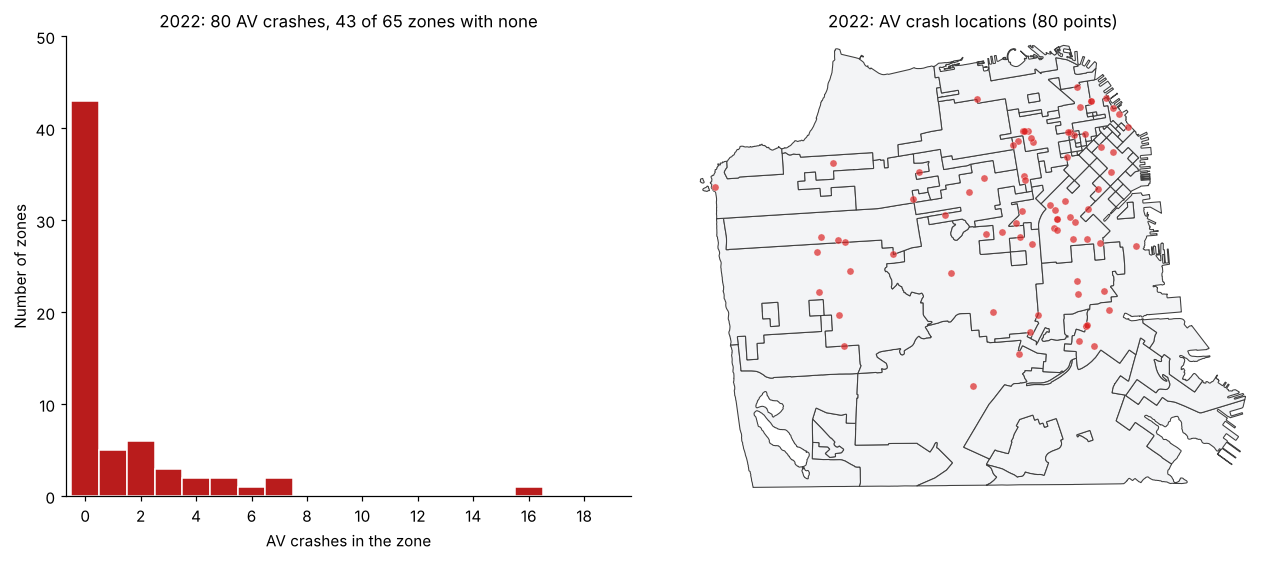}
\caption{AV crashes in 2022. Left: number of superzones by number of AV crashes in the zone. Right: superzone boundaries and the reported locations of the 80 AV crashes of the year (red dots; crashes at the same location overlap).}
\label{fig:sparsity-2022}
\end{figure}

\begin{figure}[H]
\centering
\includegraphics[width=\textwidth]{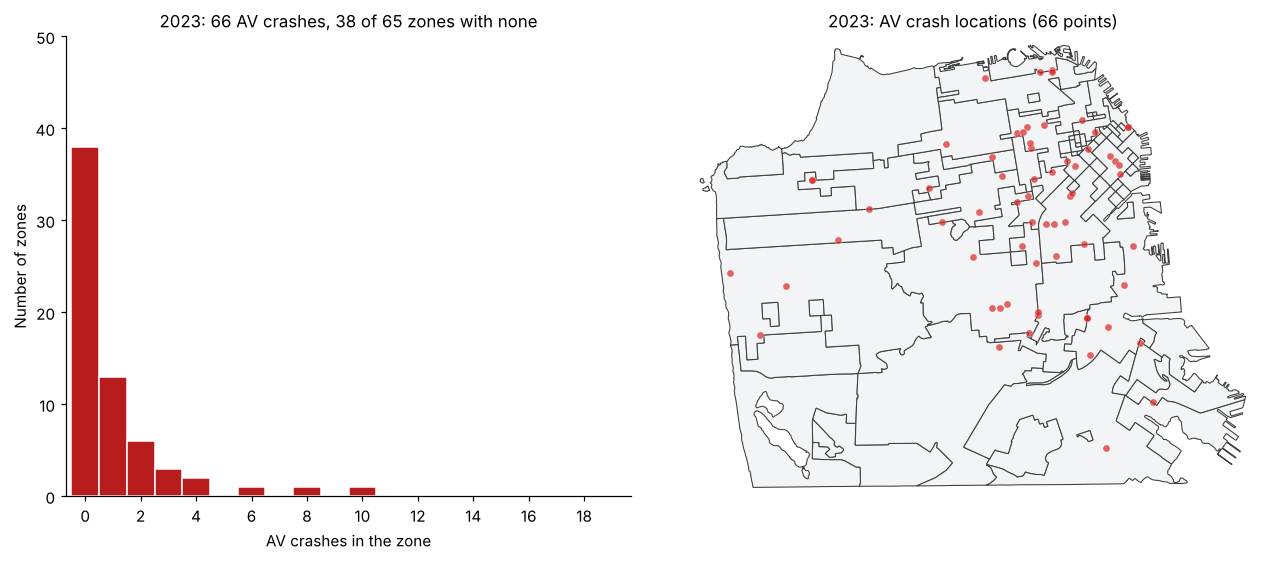}
\caption{AV crashes in 2023. Left: number of superzones by number of AV crashes in the zone. Right: superzone boundaries and the reported locations of the 66 AV crashes of the year (red dots; crashes at the same location overlap).}
\label{fig:sparsity-2023}
\end{figure}

\begin{figure}[H]
\centering
\includegraphics[width=\textwidth]{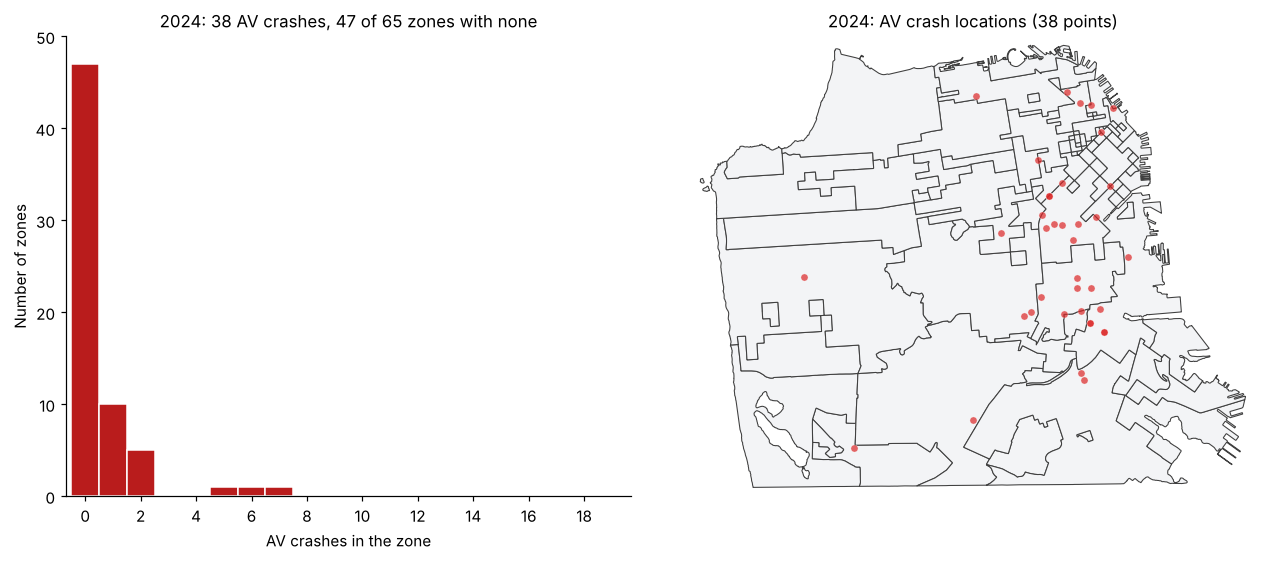}
\caption{AV crashes in 2024. Left: number of superzones by number of AV crashes in the zone. Right: superzone boundaries and the reported locations of the 38 AV crashes of the year (red dots; crashes at the same location overlap).}
\label{fig:sparsity-2024}
\end{figure}

\begin{figure}[H]
\centering
\includegraphics[width=\textwidth]{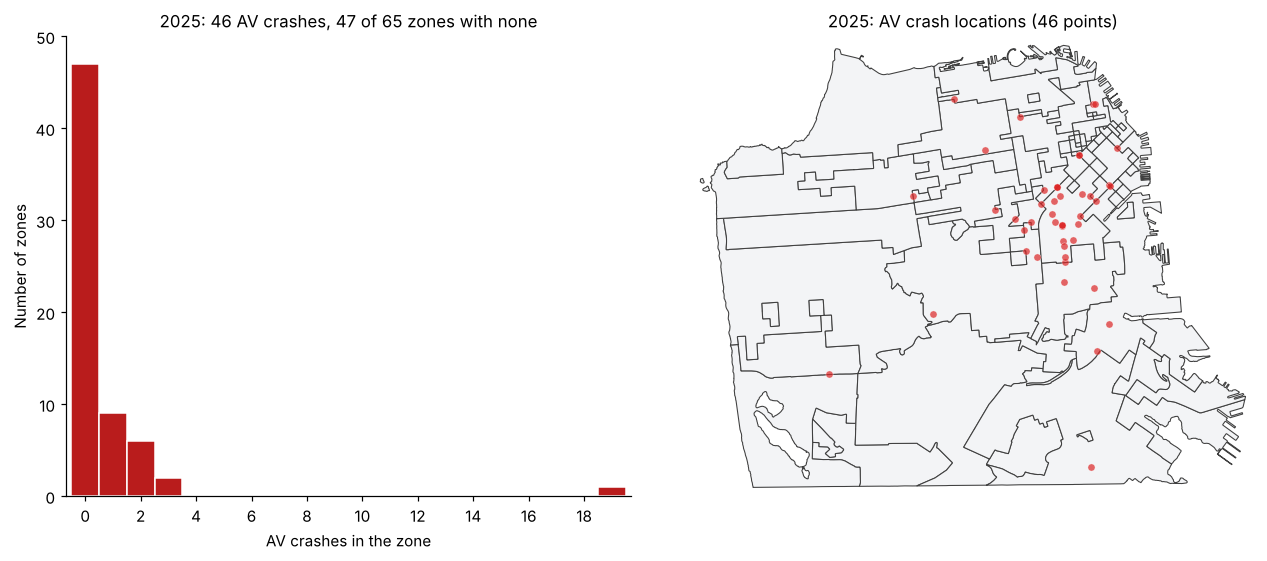}
\caption{AV crashes in 2025. Left: number of superzones by number of AV crashes in the zone. Right: superzone boundaries and the reported locations of the 46 AV crashes of the year (red dots; crashes at the same location overlap).}
\label{fig:sparsity-2025}
\end{figure}

\Cref{fig:sparsity-2021,fig:sparsity-2022,fig:sparsity-2023,fig:sparsity-2024,fig:sparsity-2025} show, for each year, the distribution of the AV crash counts across the $65$ superzones and the locations of the crashes. Each year, the zones without any AV crash form by far the largest group, and the crashes are concentrated in few zones: the five zones with the most AV crashes account for $48\%$ to $63\%$ of the crashes of the year.


\section{Implementation and additional experiments}

\subsection{Optimization}\label{sec-appendix-optimization}

Every maximum-likelihood fit in this paper (the candidate fits evaluated during forward selection, the final models, the intercept-only models and all bootstrap refits) minimizes a weighted version of the profiled negative log-likelihood \eqref{main:eqn-profile-likelihood-simplified},
\begin{equation}\label{eqn-weighted-profile}
\widetilde{L}_w(\beta)=\sum_{r}w_r\Big[\big(n_A(r)+n_H(r)\big)\log\!\big(N_H(t_r)+N_A(t_r)\,e^{\eta_r}\big)-n_A(r)\,\eta_r\Big],\qquad \eta_r=\beta^\top x(r),
\end{equation}
where $r=(u,t_r)$ runs over the zone-years of the fit, $x(r)$ includes a leading $1$ for the intercept, and $w_r=1$ except in the bootstrap refits of \Cref{sec-appendix-bootstrap}. The logarithm is evaluated as $\operatorname{logaddexp}\big(\log N_H(t_r),\,\log N_A(t_r)+\eta_r\big)$ to avoid overflow, and the gradient is
\[
\nabla\widetilde{L}_w(\beta)=\sum_r w_r\,x(r)\Big[\big(n_A(r)+n_H(r)\big)\,\sigma\big(\log N_A(t_r)-\log N_H(t_r)+\eta_r\big)-n_A(r)\Big],\qquad \sigma(z)=\frac{1}{1+e^{-z}} .
\]
The objective is convex (main text, Proposition~\ref{main:lem-profile-likelihood}) and positive weights preserve convexity.

\paragraph{Standardization inside the fit.} Before each fit, every non-intercept column $j$ is centered and scaled on the rows of that fit: $z_j(r)=(x_j(r)-m_j)/s_j$, with $m_j=\sum_r w_r x_j(r)/\sum_r w_r$ and $s_j=\big(\sum_r w_r (x_j(r)-m_j)^2/\sum_r w_r\big)^{1/2}$ ($s_j=1$ if this is $0$). The objective is minimized over the coefficients $\gamma$ of $(1,z_1,\dots,z_p)$, and the solution is mapped back to the original scale by $\beta_j=\gamma_j/s_j$ for $j\ge1$ and $\beta_0=\gamma_0-\sum_{j\ge1}\gamma_j m_j/s_j$. This is a reparametrization, so it leaves the minimizer unchanged; it only improves the conditioning of the problem. All coefficients reported in this paper are on the original scale of the (possibly log-transformed) features.

\paragraph{Solver.} The minimization uses the L-BFGS-B algorithm \citep{byrd1995lbfgsb} as implemented in \texttt{scipy.\allowbreak optimize.\allowbreak minimize} \citep{virtanen2020scipy}, with the analytic gradient above, no bounds, starting point $\gamma=0$, at most $2{,}000$ iterations, and stopping tolerances $\texttt{ftol}=10^{-14}$ on the relative decrease of the objective and $\texttt{gtol}=10^{-6}$ on the largest absolute component of the projected gradient. For the final models of the six configurations, the largest absolute component of the gradient on the original scale is at most $7.0\times10^{-5}$. At prediction time, the linear predictor $\eta$ is clipped to $[-30,30]$ before exponentiation, as a safeguard against overflow.

\subsection{Street View covariates}\label{sec-appendix-vlm}

\paragraph{Extraction.} We extract streetscape characteristics from Google Street View images using Qwen3.5-27B \citep{wang2024qwen2vlenhancingvisionlanguagemodels}. Images are sampled at the midpoint of each road segment in both travel directions. Using a fixed prompt and output schema, the model identifies lane count, bike and bus lanes, crosswalks, street parking, median separation, pavement and road condition, construction type, surrounding land use, and slope. A manual check of 31 road segments found agreement between the extracted values and human labels for the reviewed features. This is an initial quality check, rather than a formal estimate of extraction accuracy across the road network. The resulting covariates are listed in \Cref{tab:vlm-features}.

To assess the Street View covariates, we reran the complete procedure of the main text (Section~\ref{main:sec-feature-model-selection}) with these $18$ covariates added to the candidate pool before Step 1 of \Cref{sec-appendix-preprocessing}, all other settings unchanged. Besides the six configurations of the main text, the comparison includes three evaluations with test year 2023, constructed in the same way with initial training window 2021 and full training window 2021--2022. \Cref{tab:vlm} reports the result. The test log-likelihood gain is
\[
\Delta\ell=\frac{1}{m}\sum_{i=1}^{m}\Big[\log p\big(y_i;\widehat\mu_i\big)-\log p\big(y_i;\widehat\mu^{0}_i\big)\Big],
\]
where $p(y;\mu)=e^{-\mu}\mu^y/y!$, $m$ is the number of test zones, $y_i$ the observed count, and $\widehat\mu_i$ and $\widehat\mu^0_i$ the predictions of the selected model and of the intercept-only model.

\begin{table}[H]
\centering
\caption{Forward selection with and without the Street View covariates in the candidate pool. ``Without'' is the model of the main text. The intercept-only model is the same in both cases. $\Delta\ell$: mean per-zone test log-likelihood gain over the intercept-only model.}
\label{tab:vlm}
\resizebox{\textwidth}{!}{%
\begin{tabular}{l c c c l c c c c c}
\toprule
 & & \multicolumn{2}{c}{Features} & & \multicolumn{3}{c}{Test $R^2$} & \multicolumn{2}{c}{$\Delta\ell$} \\
\cmidrule(lr){3-4}\cmidrule(lr){6-8}\cmidrule(lr){9-10}
Setting & Test year & Without & With & Street View covariates selected & Intercept-only & Without & With & Without & With \\
\midrule
%%BEGIN TAB:tab_vlm (generated by make_tables.py; do not edit by hand)
Temporal & 2023 & $2$ & $3$ & \texttt{bus\_lane\_len\_share} & $0.25$ & $0.49$ & $0.43$ & $+0.077$ & $+0.087$ \\
West$\to$East & 2023 & $1$ & $1$ & -- & $-1.11$ & $-0.51$ & $-0.51$ & $+0.087$ & $+0.087$ \\
East$\to$West & 2023 & $2$ & $2$ & \texttt{land\_use\_park\_len\_share} & $0.58$ & $0.23$ & $-0.97$ & $-0.165$ & $-1.679$ \\
\hline
Temporal & 2024 & $4$ & $4$ & \texttt{bus\_lane\_len\_share} & $0.58$ & $0.56$ & $0.54$ & $-0.010$ & $-0.034$ \\
West$\to$East & 2024 & $3$ & $4$ & \texttt{road\_slope\_slight\_len\_share} & $0.69$ & $0.70$ & $0.73$ & $+0.003$ & $+0.030$ \\
East$\to$West & 2024 & $3$ & $4$ & \texttt{land\_use\_park\_len\_share} & $0.29$ & $0.35$ & $0.30$ & $+0.046$ & $+0.069$ \\
\hline
Temporal & 2025 & $3$ & $3$ & \texttt{bus\_lane\_len\_share} & $0.49$ & $0.72$ & $0.67$ & $+0.127$ & $+0.133$ \\
West$\to$East & 2025 & $3$ & $5$ & \texttt{road\_slope\_steep\_len\_share} & $0.57$ & $0.52$ & $0.34$ & $-0.024$ & $-0.294$ \\
East$\to$West & 2025 & $2$ & $2$ & -- & $-0.06$ & $-0.30$ & $-0.30$ & $-0.025$ & $-0.025$ \\
%%END TAB:tab_vlm
\bottomrule
\end{tabular}}
\end{table}

At least one Street View covariate is selected in $7$ of the $9$ evaluations. The test log-likelihood improves in $4$ evaluations, by at most $0.027$ per zone, worsens in $3$, and is unchanged in $2$. Two of the losses are large and occur in spatial holdouts: $-1.514$ per zone for east-to-west transfer in 2023, where the park length share replaces the log dropoff density, and $-0.270$ for west-to-east transfer in 2025, where the steep-slope length share is added. Because the Street View covariates are measured once per road segment, they remain fixed over time within a zone. In a spatial holdout they may capture region-specific associations that do not persist in the held-out region. Several of them are also strongly correlated with the ride-hailing densities, which are selected in the main model. For these reasons, the main model excludes them.

\subsection{Uncertainty quantification}\label{sec-appendix-bootstrap}

This subsection defines the three procedures of the main text (Section~\ref{main:sec-uncertainty-analysis}). Throughout, the selected feature set $S$ is held fixed at the one selected on the original data, so the pipelines describe uncertainty conditional on $S$; the variability of the selection itself is assessed separately in \Cref{sec-appendix-coef}. The original implementation names the procedures \pipeOne{}, \pipeTwo{}, and \pipeFour{}; these labels are retained for consistency with the main text and the reported tables. The procedures target three different quantities. \pipeOne{} quantifies the estimation uncertainty of the Poisson mean by reweighting the training data; its draws are estimated means, and no counts are simulated. \pipeTwo{} is a parametric bootstrap \citep{efron1979,davison1997bootstrap}: it simulates counts from the Poisson model at the fitted means and so quantifies the Poisson variability of the counts given the mean. \pipeFour{} quantifies the sampling variability of the test metrics.

\paragraph{Notation.} Fix a configuration. Let $\mathcal U$ be the $K$ zones of the training region, $\mathcal T$ the years of the full training window, and $\widehat\beta$ the fitted coefficient vector (intercept and features in $S$), which minimizes $\widetilde L_w$ in \eqref{eqn-weighted-profile} with all weights equal to $1$ over the zone-years $\mathcal U\times\mathcal T$. Let $\mathcal I$ be the set of $m$ test zones and $t^\ast$ the test year. For $i\in\mathcal I$ and a coefficient vector $\beta$, the predicted mean is
\[
\mu_i(\beta)=n_H(i,t^\ast)\,\frac{N_A(t^\ast)}{N_H(t^\ast)}\,e^{\beta^\top x(i,t^\ast)},\qquad \widehat\mu_i=\mu_i(\widehat\beta),
\]
which equals $\widehat\lambda(i,t^\ast)N_A(t^\ast)e^{\beta^\top x(i,t^\ast)}$ with the baseline estimate $\widehat\lambda(i,t^\ast)=n_H(i,t^\ast)/N_H(t^\ast)$ of the main text (Section~\ref{main:sec-prediction}); in particular $\widehat\mu_i=0$ when zone $i$ has no HV crash in the test year. The observed counts are $y_i=n_A(i,t^\ast)$.

\paragraph{Random weighting.} The ordinary bootstrap \citep{efron1979} resamples $K$ units with replacement, which amounts to weighting unit $k$ by a multinomial count $M_k$, with $(M_1,\dots,M_K)\sim\mathrm{Multinomial}(K;1/K,\dots,1/K)$. The Bayesian bootstrap \citep{rubin1981bayesian} replaces these counts by continuous weights $W_k=K D_k$ with $(D_1,\dots,D_K)\sim\mathrm{Dirichlet}(1,\dots,1)$, and the weighted likelihood bootstrap \citep{newton1994weighted} recomputes a maximum-likelihood estimate by maximizing the likelihood with each unit's contribution multiplied by its weight. We use the scaled Dirichlet random-weighting construction discussed by Shao and Tu \cite{shao1995jackknife} (Chapter~10), drawing on earlier work by Zheng \citep{zheng1987random} and Tu and Zheng \citep{tu1987edgeworth}: the weights are
\[
W_k=K D_k,\qquad (D_1,\dots,D_K)\sim\mathrm{Dirichlet}(4,\dots,4),
\]
and the deviation of the reweighted estimate $\widetilde\theta$ from the unweighted estimate $\widehat\theta$ is doubled, $\theta^\ast=\widehat\theta+2(\widetilde\theta-\widehat\theta)$. The rationale is a moment calculation. As $K\to\infty$, $W_k$ tends in distribution to a $\mathrm{Gamma}(4,1/4)$ variable, which has mean $1$, variance $1/4$ and third central moment $1/8$. For a weighted mean $\widetilde\theta=K^{-1}\sum_k W_k z_k$ with $\sum_k W_k=K$, the doubled deviation is $\theta^\ast-\widehat\theta=K^{-1}\sum_k V_k(z_k-\bar z)$ with $V_k=2(W_k-1)$, whose limiting distribution has mean $0$, variance $4\cdot\tfrac14=1$ and third central moment $8\cdot\tfrac18=1$. These are the first three moments of $M_k-1$ in the ordinary bootstrap, whose limit $\mathrm{Poisson}(1)-1$ has mean $0$, variance $1$ and third central moment $1$. The Dirichlet$(1,\dots,1)$ weights of the Bayesian bootstrap, by contrast, have third central moment $2$. This matching of low-order moments motivates the higher-order approximation for smooth statistics developed in the random-weighting literature \citep{tu1987edgeworth,zheng1987random,shao1995jackknife}. It does not by itself establish finite-sample coverage for every nonlinear statistic or for the present zone-clustered application. Compared with resampling, continuous positive weights keep every zone in every refit, which matters here because a resample of $29$ to $65$ zones omits about a third of them and, with them, possibly most of the AV crashes; positive weights also keep the weighted objective convex. All pipelines use $B=200$ draws.

\paragraph{Zone-cluster weighting of the training data.} In the training pipelines, all zone-years of a zone receive the same weight. This is a cluster-level random-weighting bootstrap with zones as clusters \citep{davison1997bootstrap,field2007bootstrapping,cameron2008bootstrap}. It is needed because the residuals of the fitted model are correlated across years within a zone. For the training rows with $\widehat\mu>10^{-8}$, define the Pearson residuals $\rho(u,t)=\big(n_A(u,t)-\widehat\mu(u,t)\big)/\widehat\mu(u,t)^{1/2}$. In the 2025 temporal holdout, the correlation between the residuals of the same zone in consecutive training years is $0.18$ for the selected model and $0.27$ for the intercept-only model, and the intra-class correlation, $\mathrm{ICC}=(\mathrm{VR}-1)/(T-1)$ with $\mathrm{VR}=T\,\mathrm{Var}_u\big(T^{-1}\sum_t\rho(u,t)\big)/\mathrm{Var}_{u,t}\big(\rho(u,t)\big)$ computed on the zones observed in all $T$ training years, is $0.11$ and $0.20$, respectively. In the 2024 temporal holdout, the corresponding values are $0.22$ and $0.36$ for the lag-one correlation and $0.12$ and $0.26$ for the ICC. Seven of the eight statistics exceed the 97.5th percentile of their distribution under $2{,}000$ permutations that shuffle the residuals across zones independently within each year (largest one-sided permutation $p$-value $0.023$; the exception is the ICC of the selected model in 2024, with $p=0.063$). A bootstrap that reweighted zone-years independently would ignore this dependence and understate the uncertainty.

\paragraph{\pipeOne{}: estimation uncertainty of the Poisson mean (training reweighting; output: estimated means).} For $b=1,\dots,B$:
\begin{enumerate}
    \item draw $(D_1,\dots,D_K)\sim\mathrm{Dirichlet}(4,\dots,4)$ and set $W_u=K D_u$ for $u\in\mathcal U$;
    \item compute $\widetilde\beta^{(b)}=\arg\min_\beta \widetilde L_w(\beta)$ with weights $w_{(u,t)}=W_u$ for all $(u,t)\in\mathcal U\times\mathcal T$, using the solver of \Cref{sec-appendix-optimization} on the features in $S$;
    \item set $\beta^{(b)}=\widehat\beta+2\big(\widetilde\beta^{(b)}-\widehat\beta\big)$ and $T_1^{(b)}=\sum_{i\in\mathcal I}\mu_i(\beta^{(b)})$.
\end{enumerate}
Since $\log\mu_i(\beta)$ is linear in $\beta$, $\mu_i(\beta^{(b)})=\widehat\mu_i\big(\mu_i(\widetilde\beta^{(b)})/\widehat\mu_i\big)^2$, i.e., the doubling of the coefficient deviation is a doubling of the deviation of every $\log\mu_i$. The percentiles of $T_1^{(1)},\dots,T_1^{(B)}$ yield a resampling-based uncertainty interval for the expected total $\sum_i\mu_i(\beta)$, given the HV counts and covariates of the test year. Because $T_1^{(b)}$ is an estimated mean rather than a count, this interval is not meant to contain the observed total $\sum_i y_i$, which also carries Poisson variability; \pipeTwo{} separately assesses compatibility with the observed total under the fitted Poisson model, holding the fitted coefficients fixed. The coefficient intervals of \Cref{sec-appendix-coef} are the percentiles of the components of $\beta^{(1)},\dots,\beta^{(B)}$. Of the 1,200 bootstrap refits, 18 triggered an L-BFGS-B line-search termination before satisfying the gradient tolerance. These terminations reflect floating-point precision rather than optimization failure: restarting the affected fits with BFGS reduced the objective by at most $1.5\times10^{-11}$ and changed the coefficients by at most $7\times10^{-8}$. All refits were therefore retained.

\paragraph{\pipeTwo{}: Poisson variability of the counts given the mean (parametric bootstrap; output: counts).} For $b=1,\dots,B$, draw $y_i^{\ast(b)}\sim\mathrm{Poisson}(\widehat\mu_i)$ independently for $i\in\mathcal I$ and set $T_2^{(b)}=\sum_i y_i^{\ast(b)}$. This is the distribution of the test-set total if the fitted model were the true one; it ignores the estimation uncertainty of $\widehat\beta$.

\paragraph{\pipeFour{}: sampling uncertainty of the test metrics (test-zone reweighting; output: metrics).} The predictions $\widehat\mu_i$ are held fixed. For weights $w=(w_i)_{i\in\mathcal I}$ with $w_i\ge0$ and $\sum_i w_i=1$, define the weighted metrics
\begin{align*}
R^2_w&=1-\frac{\sum_i w_i(y_i-\widehat\mu_i)^2}{\sum_i w_i(y_i-\bar y_w)^2},\qquad \bar y_w=\sum_i w_iy_i,\\
\mathrm{MAE}_w&=\sum_i w_i\,|y_i-\widehat\mu_i|,\\
\mathrm{Dev}_w&=m\sum_i w_i\, d_i,\qquad d_i=2\Big[y_i\log\frac{y_i}{\widehat\mu_i}-(y_i-\widehat\mu_i)\Big],\\
\tau_{b,w}&=\frac{\sum_{i<j}w_iw_j\,\mathrm{sgn}(y_i-y_j)\,\mathrm{sgn}(\widehat\mu_i-\widehat\mu_j)}{\Big(\sum_{i<j}w_iw_j\,\mathbf 1\{y_i\ne y_j\}\sum_{i<j}w_iw_j\,\mathbf 1\{\widehat\mu_i\ne\widehat\mu_j\}\Big)^{1/2}},
\end{align*}
with $0\log0=0$ (and $\widehat\mu_i$ floored at $10^{-10}$ in $d_i$). With $w_i=1/m$, these are the usual $R^2$, MAE, Poisson deviance and Kendall's $\tau_b$ \citep{kendall1945ties}; we write $\widehat M$ for the value of a metric at these uniform weights. For $b=1,\dots,B$, draw $w^{(b)}\sim\mathrm{Dirichlet}(4,\dots,4)$ over the $m$ test zones and set $M^{(b)}=\widehat M+2\big(M_{w^{(b)}}-\widehat M\big)$. The percentiles of $M^{(1)},\dots,M^{(B)}$ describe how the metric would vary across samples of test zones similar to the observed ones, for a fixed fitted model. They do not include the estimation uncertainty of $\widehat\beta$.

\paragraph{Summaries.} For each pipeline we report the median of the $B$ draws, the scaled median absolute deviation $1.4826\cdot\mathrm{median}_b|T^{(b)}-\mathrm{median}(T)|$, and the 2.5th and 97.5th percentiles, computed with linear interpolation between order statistics. Because $B=200$, the second and third decimals of the interval endpoints are subject to Monte Carlo error.

\subsection{Coefficient estimates and selection stability}\label{sec-appendix-coef}

\Cref{tab:coef} reports, for each configuration, the estimated coefficients of the selected model with their \pipeOne{} intervals. The coefficients multiply the features on their modeling scale: the ride-hailing dropoff density, the fatality count and the product of the HV crash count and the intersection share enter as $\log(1+x)$, and the shares as proportions in $[0,1]$, so that, for example, a coefficient of $-20$ on a share corresponds to a factor $e^{-0.2}\approx0.82$ in the AV-to-HV ratio per percentage point. These intervals are conditional on the selected set. To assess the stability of the selection itself, we repeated the complete forward selection (Step 6 of \Cref{sec-appendix-preprocessing}, on the same candidate pool) on $200$ reweighted versions of the full training window, with Bayesian bootstrap zone weights $W_u=K D_u$, $(D_1,\dots,D_K)\sim\mathrm{Dirichlet}(1,\dots,1)$, shared across years within a zone, and seed $7$. No rescaling is applied here, since the quantity of interest is a selected set rather than an estimate. The last column of \Cref{tab:coef} gives the fraction of these draws in which each selected feature is selected. Repeating the selection with all weights equal to $1$ reproduces the selected set of the main text in all six configurations. Across the reweighted repetitions, the first feature added on the original data is selected in $40.5\%$ (east-to-west, 2024) to $84\%$ (west-to-east, 2025) of the draws, and the second in $37.5\%$ to $73.5\%$. The third and fourth features of the 2024 temporal model, the rain share and the intersection term, are selected in $43.5\%$ and $34\%$ of the draws, and the third feature of the 2025 temporal model, the log fatality count, in only $9\%$. The exact selected set is much less stable: the most frequent set occurs in at most $9.5\%$ of the draws, and the median number of selected features across draws is $2$ to $4$, against $2$ to $4$ on the original data. The reported coefficient intervals therefore ignore the uncertainty of the selection.

\begin{table}[H]
\centering
\caption{Coefficients of the selected models. ``Estimate'' is $\widehat\beta$; ``Median'', ``MAD'' (scaled median absolute deviation) and ``95\% interval'' summarize the $200$ \pipeOne{} draws $\beta^{(b)}$. ``Selected'' is the fraction of $200$ reweighted repetitions of the forward selection in which the feature is selected. Coefficients with absolute value above $10$ are rounded to one decimal.}
\label{tab:coef}
\small
\begin{tabular}{l l c c c c c}
\toprule
Setting & Feature & Estimate & Median & MAD & 95\% interval & Selected \\
\midrule
%%BEGIN TAB:tab_supp_coef (generated by make_tables.py; do not edit by hand)
Temporal 2024 & Intercept & $1.061$ & $1.075$ & $0.557$ & $[-0.032,\,2.074]$ & -- \\
 & $\log(1+{}$Dropoff density$)$ & $0.285$ & $0.285$ & $0.085$ & $[0.089,\,0.480]$ & $0.69$ \\
 & Fatal-severity share & $-31.7$ & $-31.9$ & $10.7$ & $[-53.7,\,-12.9]$ & $0.70$ \\
 & Rain share & $-6.9$ & $-7.0$ & $2.6$ & $[-12.0,\,-1.2]$ & $0.43$ \\
 & $\log(1+{}$HV crashes$\times$intersection share$)$ & $0.223$ & $0.226$ & $0.094$ & $[0.070,\,0.427]$ & $0.34$ \\
\hline
Temporal 2025 & Intercept & $1.447$ & $1.491$ & $0.482$ & $[0.617,\,2.267]$ & -- \\
 & $\log(1+{}$Dropoff density$)$ & $0.289$ & $0.282$ & $0.093$ & $[0.130,\,0.454]$ & $0.76$ \\
 & Fatal-severity share & $-41.0$ & $-42.2$ & $11.7$ & $[-67.3,\,-20.0]$ & $0.73$ \\
 & $\log(1+{}$Fatality count$)$ & $0.364$ & $0.381$ & $0.127$ & $[0.085,\,0.616]$ & $0.09$ \\
\hline
West$\to$East 2024 & Intercept & $2.944$ & $2.923$ & $0.308$ & $[2.491,\,3.558]$ & -- \\
 & Fatal-crash share & $-32.3$ & $-31.7$ & $12.2$ & $[-54.7,\,-5.2]$ & $0.73$ \\
 & Severe-injury share & $5.539$ & $5.654$ & $1.961$ & $[1.732,\,8.932]$ & $0.57$ \\
 & Medical share & $-9.2$ & $-9.7$ & $2.8$ & $[-15.8,\,-4.2]$ & $0.39$ \\
\hline
West$\to$East 2025 & Intercept & $2.897$ & $2.906$ & $0.306$ & $[2.468,\,3.506]$ & -- \\
 & Fatalities per crash & $-29.5$ & $-30.0$ & $9.6$ & $[-47.3,\,-14.6]$ & $0.84$ \\
 & Medical share & $-10.5$ & $-10.8$ & $3.1$ & $[-18.3,\,-5.1]$ & $0.62$ \\
 & Severe-injury share & $5.461$ & $5.242$ & $1.612$ & $[1.420,\,9.334]$ & $0.59$ \\
\hline
East$\to$West 2024 & Intercept & $1.392$ & $1.504$ & $0.709$ & $[-0.107,\,2.759]$ & -- \\
 & $\log(1+{}$Dropoff density$)$ & $0.284$ & $0.274$ & $0.127$ & $[0.007,\,0.514]$ & $0.41$ \\
 & Wet-road share & $-9.0$ & $-9.0$ & $2.0$ & $[-12.5,\,-4.0]$ & $0.43$ \\
 & $\log(1+{}$Fatality count$)$ & $0.411$ & $0.422$ & $0.192$ & $[0.023,\,0.812]$ & $0.38$ \\
\hline
East$\to$West 2025 & Intercept & $-0.082$ & $-0.069$ & $0.477$ & $[-1.092,\,0.855]$ & -- \\
 & $\log(1+{}$Dropoff density$)$ & $0.462$ & $0.453$ & $0.084$ & $[0.294,\,0.646]$ & $0.58$ \\
 & Industrial share & $12.0$ & $12.3$ & $2.1$ & $[8.5,\,16.7]$ & $0.38$ \\
%%END TAB:tab_supp_coef
\bottomrule
\end{tabular}
\end{table}

\Cref{tab:null-coef} reports the same analysis for the intercept-only model, whose only coefficient is the intercept $\beta_0$. The $200$ refits use the same zone weights as those of \Cref{tab:coef} (same seed), and the point estimate minimizes $\widetilde L$ in \eqref{main:eqn-profile-likelihood-simplified} with $x(i,t)=1$. In this model the fitted AV-to-HV crash-count multiplier $e^{\beta_0}$ is constant across zone-years after accounting for the fleet-mileage factor. Because the recorded crash outcomes and exposure estimates differ between the fleets, this fitted multiplier is not a directly identified relative per-mile crash risk. Its estimate is close to the pooled ratio $\big(\sum n_A/\sum_t N_A(t)\big)\big/\big(\sum n_H/\sum_t N_H(t)\big)$ of the training data, which for the temporal holdouts equals $13.9$ and $13.7$ (main text, Section~\ref{main:sec-results-rolling}). The intercept is positive in every configuration, and so is every one of its $1{,}200$ reweighted values (the smallest is $1.32$): the fitted multiplier ranges from approximately $11$ to $18$ across configurations. This is not by itself a comparison of safety. The two crash records are compiled under different reporting rules: AV operators must report every collision in autonomous mode to the California DMV \citep{CADMVAVcollision}, whereas the HV record consists of police-reported injury collisions from TIMS \citep{TIMS} (every HV crash in our data has a severity between complaint of pain and fatal); moreover, $N_A(t)$ is the AV testing mileage attributed to San Francisco from the statewide reports (main text, Section~\ref{main:sec-data-sources}), and the AV records cover autonomous testing only. The intercept absorbs these differences along with any difference in risk. The estimate is higher when the model is trained on the western region ($e^{\widehat\beta_0}=17.8$ and $16.2$) than on the eastern region ($10.6$ and $11.7$), a regional difference of the same kind as the persistent zone effects of \Cref{sec-appendix-bootstrap}. In the selected models of \Cref{tab:coef}, by contrast, the intercept is the fitted log crash-count multiplier when all selected features equal zero. For the log dropoff density, zero lies below the smallest value in the data, so the value of the intercept, and its sign (negative in the east-to-west model of 2025), depend on which features are selected and are not interpretable by themselves.

\begin{table}[H]
\centering
\caption{Intercept of the intercept-only model. ``Estimate'' is $\widehat\beta_0$; ``Median'', ``MAD'' (scaled median absolute deviation) and ``95\% interval'' summarize the $200$ \pipeOne{} draws $\beta_0^{(b)}$, computed with the same zone weights as \Cref{tab:coef}. The last two columns give the fitted mileage-adjusted AV-to-HV crash-count multiplier, $e^{\beta_0}$, at the estimate and at the endpoints of the interval.}
\label{tab:null-coef}
\small
\begin{tabular}{l c c c c c c}
\toprule
Setting & Estimate & Median & MAD & 95\% interval & $e^{\widehat\beta_0}$ & 95\% interval of $e^{\beta_0}$ \\
\midrule
%%BEGIN TAB:tab_supp_null_coef (generated by make_tables.py; do not edit by hand)
Temporal 2024 & $2.642$ & $2.640$ & $0.123$ & $[2.367,\,2.858]$ & $14.0$ & $[10.7,\,17.4]$ \\
Temporal 2025 & $2.629$ & $2.628$ & $0.118$ & $[2.332,\,2.829]$ & $13.9$ & $[10.3,\,16.9]$ \\
West$\to$East 2024 & $2.880$ & $2.886$ & $0.112$ & $[2.554,\,3.142]$ & $17.8$ & $[12.9,\,23.1]$ \\
West$\to$East 2025 & $2.783$ & $2.778$ & $0.116$ & $[2.533,\,3.037]$ & $16.2$ & $[12.6,\,20.9]$ \\
East$\to$West 2024 & $2.356$ & $2.337$ & $0.253$ & $[1.894,\,2.726]$ & $10.6$ & $[6.6,\,15.3]$ \\
East$\to$West 2025 & $2.462$ & $2.441$ & $0.220$ & $[2.022,\,2.835]$ & $11.7$ & $[7.6,\,17.0]$ \\
%%END TAB:tab_supp_null_coef
\bottomrule
\end{tabular}
\end{table}

\subsection{Additional experiment results}\label{sec-appendix-results}

\Cref{tab:supp-q-r2,tab:supp-q-tau,tab:supp-q-mae,tab:supp-q-dev} report the full summaries of \pipeFour{}, \Cref{tab:supp-q-p1} those of \pipeOne{} (estimated means), and \Cref{tab:supp-q-p2} those of \pipeTwo{} (simulated counts), for the selected model (``Full'') and the intercept-only model (``Null'') in all six configurations. Each table gives the observed value and the $2.5$th, $5$th, $25$th, $50$th, $75$th, $95$th and $97.5$th percentiles of the draws; the $2.5$th and $97.5$th percentiles are the endpoints of the 95\% intervals of the main text, and the $5$th and $95$th those of 90\% intervals.

\begin{table}[H]
\centering
\caption{\pipeFour{}: $R^2$. ``Observed'' is the metric on the test set. $P_q$ is the $q$-th percentile of the $200$ draws (linear interpolation between order statistics) and MAD their scaled median absolute deviation.}
\label{tab:supp-q-r2}
\small
\begin{tabular}{l l c c c c c c c c c}
\toprule
Setting & Model & Observed & $P_{2.5}$ & $P_{5}$ & $P_{25}$ & $P_{50}$ & $P_{75}$ & $P_{95}$ & $P_{97.5}$ & MAD \\
\midrule
%%BEGIN TAB:tab_supp_q_r2 (generated by make_tables.py; do not edit by hand)
Temporal 2024 & Full & $0.56$ & $0.28$ & $0.31$ & $0.43$ & $0.53$ & $0.64$ & $0.80$ & $0.86$ & $0.16$ \\
 & Null & $0.58$ & $0.33$ & $0.37$ & $0.46$ & $0.54$ & $0.64$ & $0.78$ & $0.80$ & $0.13$ \\
\hline
Temporal 2025 & Full & $0.72$ & $0.34$ & $0.42$ & $0.60$ & $0.70$ & $0.77$ & $0.85$ & $0.86$ & $0.12$ \\
 & Null & $0.49$ & $0.10$ & $0.15$ & $0.35$ & $0.47$ & $0.53$ & $0.59$ & $0.60$ & $0.13$ \\
\hline
West$\to$East 2024 & Full & $0.70$ & $0.44$ & $0.51$ & $0.63$ & $0.70$ & $0.76$ & $0.85$ & $0.86$ & $0.10$ \\
 & Null & $0.69$ & $0.40$ & $0.45$ & $0.59$ & $0.66$ & $0.75$ & $0.87$ & $0.93$ & $0.12$ \\
\hline
West$\to$East 2025 & Full & $0.52$ & $0.34$ & $0.40$ & $0.49$ & $0.52$ & $0.54$ & $0.56$ & $0.56$ & $0.03$ \\
 & Null & $0.57$ & $0.16$ & $0.21$ & $0.47$ & $0.55$ & $0.61$ & $0.67$ & $0.67$ & $0.10$ \\
\hline
East$\to$West 2024 & Full & $0.35$ & $-0.05$ & $0.04$ & $0.21$ & $0.35$ & $0.45$ & $0.61$ & $0.65$ & $0.18$ \\
 & Null & $0.29$ & $-0.20$ & $-0.08$ & $0.11$ & $0.25$ & $0.39$ & $0.58$ & $0.65$ & $0.21$ \\
\hline
East$\to$West 2025 & Full & $-0.30$ & $-2.18$ & $-1.83$ & $-0.76$ & $-0.29$ & $0.18$ & $0.66$ & $0.73$ & $0.71$ \\
 & Null & $-0.06$ & $-1.52$ & $-1.16$ & $-0.41$ & $-0.14$ & $0.17$ & $0.57$ & $0.73$ & $0.43$ \\
%%END TAB:tab_supp_q_r2
\bottomrule
\end{tabular}
\end{table}

\begin{table}[H]
\centering
\caption{\pipeFour{}: Kendall's $\tau_b$. ``Observed'' is the metric on the test set. $P_q$ is the $q$-th percentile of the $200$ draws (linear interpolation between order statistics) and MAD their scaled median absolute deviation.}
\label{tab:supp-q-tau}
\small
\begin{tabular}{l l c c c c c c c c c}
\toprule
Setting & Model & Observed & $P_{2.5}$ & $P_{5}$ & $P_{25}$ & $P_{50}$ & $P_{75}$ & $P_{95}$ & $P_{97.5}$ & MAD \\
\midrule
%%BEGIN TAB:tab_supp_q_tau (generated by make_tables.py; do not edit by hand)
Temporal 2024 & Full & $0.53$ & $0.43$ & $0.45$ & $0.49$ & $0.53$ & $0.56$ & $0.61$ & $0.64$ & $0.05$ \\
 & Null & $0.54$ & $0.40$ & $0.43$ & $0.50$ & $0.54$ & $0.58$ & $0.64$ & $0.64$ & $0.06$ \\
\hline
Temporal 2025 & Full & $0.51$ & $0.37$ & $0.39$ & $0.45$ & $0.50$ & $0.55$ & $0.61$ & $0.62$ & $0.07$ \\
 & Null & $0.46$ & $0.29$ & $0.32$ & $0.41$ & $0.46$ & $0.50$ & $0.56$ & $0.57$ & $0.07$ \\
\hline
West$\to$East 2024 & Full & $0.63$ & $0.51$ & $0.52$ & $0.59$ & $0.64$ & $0.69$ & $0.74$ & $0.75$ & $0.07$ \\
 & Null & $0.66$ & $0.53$ & $0.54$ & $0.60$ & $0.66$ & $0.71$ & $0.78$ & $0.80$ & $0.08$ \\
\hline
West$\to$East 2025 & Full & $0.50$ & $0.33$ & $0.37$ & $0.45$ & $0.51$ & $0.56$ & $0.64$ & $0.67$ & $0.08$ \\
 & Null & $0.51$ & $0.32$ & $0.35$ & $0.46$ & $0.51$ & $0.56$ & $0.63$ & $0.66$ & $0.08$ \\
\hline
East$\to$West 2024 & Full & $0.51$ & $0.35$ & $0.37$ & $0.46$ & $0.52$ & $0.57$ & $0.62$ & $0.64$ & $0.08$ \\
 & Null & $0.44$ & $0.29$ & $0.31$ & $0.37$ & $0.43$ & $0.49$ & $0.56$ & $0.59$ & $0.09$ \\
\hline
East$\to$West 2025 & Full & $0.40$ & $0.18$ & $0.25$ & $0.32$ & $0.40$ & $0.47$ & $0.56$ & $0.58$ & $0.11$ \\
 & Null & $0.40$ & $0.24$ & $0.26$ & $0.33$ & $0.40$ & $0.46$ & $0.55$ & $0.57$ & $0.10$ \\
%%END TAB:tab_supp_q_tau
\bottomrule
\end{tabular}
\end{table}

\begin{table}[H]
\centering
\caption{\pipeFour{}: MAE. ``Observed'' is the metric on the test set. $P_q$ is the $q$-th percentile of the $200$ draws (linear interpolation between order statistics) and MAD their scaled median absolute deviation.}
\label{tab:supp-q-mae}
\small
\begin{tabular}{l l c c c c c c c c c}
\toprule
Setting & Model & Observed & $P_{2.5}$ & $P_{5}$ & $P_{25}$ & $P_{50}$ & $P_{75}$ & $P_{95}$ & $P_{97.5}$ & MAD \\
\midrule
%%BEGIN TAB:tab_supp_q_mae (generated by make_tables.py; do not edit by hand)
Temporal 2024 & Full & $0.44$ & $0.26$ & $0.28$ & $0.36$ & $0.43$ & $0.49$ & $0.56$ & $0.60$ & $0.10$ \\
 & Null & $0.48$ & $0.32$ & $0.35$ & $0.42$ & $0.49$ & $0.55$ & $0.65$ & $0.68$ & $0.09$ \\
\hline
Temporal 2025 & Full & $0.66$ & $0.42$ & $0.47$ & $0.56$ & $0.64$ & $0.74$ & $0.87$ & $0.90$ & $0.13$ \\
 & Null & $0.77$ & $0.46$ & $0.49$ & $0.63$ & $0.76$ & $0.88$ & $1.13$ & $1.17$ & $0.19$ \\
\hline
West$\to$East 2024 & Full & $0.59$ & $0.32$ & $0.35$ & $0.49$ & $0.57$ & $0.69$ & $0.83$ & $0.87$ & $0.16$ \\
 & Null & $0.56$ & $0.31$ & $0.33$ & $0.46$ & $0.56$ & $0.66$ & $0.80$ & $0.90$ & $0.15$ \\
\hline
West$\to$East 2025 & Full & $1.02$ & $0.39$ & $0.48$ & $0.74$ & $0.96$ & $1.26$ & $1.83$ & $1.96$ & $0.37$ \\
 & Null & $1.03$ & $0.48$ & $0.51$ & $0.75$ & $0.97$ & $1.22$ & $1.63$ & $1.70$ & $0.34$ \\
\hline
East$\to$West 2024 & Full & $0.31$ & $0.17$ & $0.18$ & $0.26$ & $0.31$ & $0.36$ & $0.42$ & $0.46$ & $0.07$ \\
 & Null & $0.33$ & $0.19$ & $0.21$ & $0.28$ & $0.33$ & $0.39$ & $0.46$ & $0.48$ & $0.08$ \\
\hline
East$\to$West 2025 & Full & $0.53$ & $0.34$ & $0.36$ & $0.45$ & $0.52$ & $0.58$ & $0.69$ & $0.71$ & $0.10$ \\
 & Null & $0.50$ & $0.33$ & $0.37$ & $0.44$ & $0.50$ & $0.56$ & $0.65$ & $0.67$ & $0.09$ \\
%%END TAB:tab_supp_q_mae
\bottomrule
\end{tabular}
\end{table}

\begin{table}[H]
\centering
\caption{\pipeFour{}: Poisson deviance. ``Observed'' is the metric on the test set. $P_q$ is the $q$-th percentile of the $200$ draws (linear interpolation between order statistics) and MAD their scaled median absolute deviation.}
\label{tab:supp-q-dev}
\small
\begin{tabular}{l l c c c c c c c c c}
\toprule
Setting & Model & Observed & $P_{2.5}$ & $P_{5}$ & $P_{25}$ & $P_{50}$ & $P_{75}$ & $P_{95}$ & $P_{97.5}$ & MAD \\
\midrule
%%BEGIN TAB:tab_supp_q_dev (generated by make_tables.py; do not edit by hand)
Temporal 2024 & Full & $45.6$ & $26.3$ & $27.6$ & $37.5$ & $44.6$ & $50.0$ & $58.6$ & $61.1$ & $9.2$ \\
 & Null & $44.3$ & $28.6$ & $31.3$ & $39.2$ & $44.7$ & $51.3$ & $60.0$ & $61.6$ & $9.1$ \\
\hline
Temporal 2025 & Full & $57.4$ & $38.2$ & $39.9$ & $48.9$ & $56.2$ & $64.5$ & $75.1$ & $78.1$ & $12.0$ \\
 & Null & $73.9$ & $47.4$ & $50.1$ & $64.2$ & $74.2$ & $85.0$ & $100.9$ & $108.2$ & $15.4$ \\
\hline
West$\to$East 2024 & Full & $18.3$ & $10.2$ & $11.6$ & $14.8$ & $17.6$ & $21.0$ & $25.1$ & $26.7$ & $4.5$ \\
 & Null & $18.5$ & $9.6$ & $11.1$ & $15.4$ & $18.6$ & $21.6$ & $25.4$ & $27.0$ & $4.6$ \\
\hline
West$\to$East 2025 & Full & $40.9$ & $18.3$ & $21.3$ & $30.6$ & $39.3$ & $49.7$ & $68.8$ & $74.2$ & $13.8$ \\
 & Null & $39.5$ & $19.3$ & $22.8$ & $31.5$ & $37.9$ & $47.0$ & $57.7$ & $60.8$ & $11.0$ \\
\hline
East$\to$West 2024 & Full & $18.6$ & $8.8$ & $9.1$ & $15.0$ & $18.6$ & $22.0$ & $28.5$ & $30.3$ & $5.3$ \\
 & Null & $21.9$ & $12.6$ & $13.2$ & $18.5$ & $21.4$ & $25.9$ & $30.7$ & $32.0$ & $5.8$ \\
\hline
East$\to$West 2025 & Full & $32.0$ & $18.4$ & $20.0$ & $25.8$ & $30.9$ & $36.3$ & $44.1$ & $46.8$ & $7.7$ \\
 & Null & $30.3$ & $18.5$ & $20.2$ & $26.0$ & $29.6$ & $34.7$ & $39.6$ & $41.9$ & $6.5$ \\
%%END TAB:tab_supp_q_dev
\bottomrule
\end{tabular}
\end{table}

\begin{table}[H]
\centering
\caption{\pipeOne{}: estimated expected test-set total $\sum_i\mu_i(\beta)$. ``Observed'' is the point estimate $\sum_i\widehat\mu_i$; the draws are estimated means, not counts. $P_q$ is the $q$-th percentile of the $200$ draws (linear interpolation between order statistics) and MAD their scaled median absolute deviation.}
\label{tab:supp-q-p1}
\small
\begin{tabular}{l l c c c c c c c c c}
\toprule
Setting & Model & Observed & $P_{2.5}$ & $P_{5}$ & $P_{25}$ & $P_{50}$ & $P_{75}$ & $P_{95}$ & $P_{97.5}$ & MAD \\
\midrule
%%BEGIN TAB:tab_supp_q_p1 (generated by make_tables.py; do not edit by hand)
Temporal 2024 & Full & $37.0$ & $31.3$ & $32.1$ & $34.9$ & $37.9$ & $40.2$ & $43.4$ & $45.0$ & $3.9$ \\
 & Null & $40.9$ & $31.1$ & $32.1$ & $37.0$ & $40.8$ & $43.9$ & $49.0$ & $50.8$ & $5.1$ \\
\hline
Temporal 2025 & Full & $64.4$ & $55.5$ & $56.5$ & $61.2$ & $64.7$ & $68.9$ & $74.9$ & $77.4$ & $5.6$ \\
 & Null & $59.5$ & $44.2$ & $46.4$ & $55.2$ & $59.5$ & $64.7$ & $70.7$ & $72.7$ & $6.8$ \\
\hline
West$\to$East 2024 & Full & $25.9$ & $20.1$ & $20.6$ & $23.9$ & $25.9$ & $28.6$ & $32.3$ & $33.4$ & $3.4$ \\
 & Null & $26.9$ & $19.4$ & $20.7$ & $24.8$ & $27.0$ & $28.9$ & $32.5$ & $34.9$ & $3.0$ \\
\hline
West$\to$East 2025 & Full & $30.8$ & $24.0$ & $24.7$ & $28.1$ & $30.8$ & $33.7$ & $38.5$ & $40.3$ & $4.2$ \\
 & Null & $35.3$ & $27.5$ & $28.2$ & $32.8$ & $35.1$ & $38.6$ & $43.0$ & $45.5$ & $4.0$ \\
\hline
East$\to$West 2024 & Full & $10.9$ & $8.1$ & $8.4$ & $9.8$ & $10.9$ & $12.1$ & $13.8$ & $14.7$ & $1.7$ \\
 & Null & $14.8$ & $9.3$ & $9.8$ & $12.4$ & $14.5$ & $17.7$ & $21.1$ & $21.4$ & $3.7$ \\
\hline
East$\to$West 2025 & Full & $24.8$ & $19.0$ & $19.7$ & $21.9$ & $24.5$ & $26.4$ & $28.8$ & $29.4$ & $3.1$ \\
 & Null & $24.8$ & $15.9$ & $17.3$ & $20.9$ & $24.2$ & $28.1$ & $34.8$ & $35.9$ & $5.2$ \\
%%END TAB:tab_supp_q_p1
\bottomrule
\end{tabular}
\end{table}

\begin{table}[H]
\centering
\caption{\pipeTwo{}: simulated test-set totals at the fitted means. ``Observed'' is the observed number of AV crashes in the test set. $P_q$ is the $q$-th percentile of the $200$ draws (linear interpolation between order statistics) and MAD their scaled median absolute deviation.}
\label{tab:supp-q-p2}
\small
\begin{tabular}{l l c c c c c c c c c}
\toprule
Setting & Model & Observed & $P_{2.5}$ & $P_{5}$ & $P_{25}$ & $P_{50}$ & $P_{75}$ & $P_{95}$ & $P_{97.5}$ & MAD \\
\midrule
%%BEGIN TAB:tab_supp_q_p2 (generated by make_tables.py; do not edit by hand)
Temporal 2024 & Full & $38.0$ & $27.0$ & $28.0$ & $33.0$ & $37.0$ & $42.0$ & $49.0$ & $52.0$ & $7.4$ \\
 & Null & $38.0$ & $30.0$ & $30.0$ & $37.0$ & $41.0$ & $45.0$ & $55.0$ & $55.0$ & $5.9$ \\
\hline
Temporal 2025 & Full & $46.0$ & $51.0$ & $53.0$ & $59.0$ & $64.0$ & $70.0$ & $81.0$ & $82.0$ & $7.4$ \\
 & Null & $46.0$ & $46.0$ & $49.0$ & $54.0$ & $59.0$ & $65.2$ & $73.0$ & $75.0$ & $8.2$ \\
\hline
West$\to$East 2024 & Full & $26.0$ & $17.0$ & $19.0$ & $23.0$ & $26.0$ & $30.0$ & $36.0$ & $37.0$ & $5.9$ \\
 & Null & $26.0$ & $17.0$ & $19.0$ & $23.0$ & $27.0$ & $31.0$ & $38.0$ & $40.0$ & $5.9$ \\
\hline
West$\to$East 2025 & Full & $32.0$ & $22.0$ & $24.0$ & $27.0$ & $31.0$ & $35.0$ & $42.0$ & $43.0$ & $5.9$ \\
 & Null & $32.0$ & $24.0$ & $26.0$ & $30.0$ & $34.0$ & $39.0$ & $47.0$ & $50.0$ & $5.9$ \\
\hline
East$\to$West 2024 & Full & $12.0$ & $6.0$ & $6.0$ & $9.0$ & $11.0$ & $13.0$ & $16.0$ & $18.0$ & $3.0$ \\
 & Null & $12.0$ & $7.0$ & $8.0$ & $13.0$ & $15.0$ & $17.0$ & $22.0$ & $23.0$ & $3.0$ \\
\hline
East$\to$West 2025 & Full & $14.0$ & $16.0$ & $17.0$ & $21.0$ & $25.0$ & $28.0$ & $33.0$ & $34.0$ & $5.9$ \\
 & Null & $14.0$ & $16.0$ & $17.0$ & $21.0$ & $25.0$ & $28.0$ & $34.0$ & $36.0$ & $5.9$ \\
%%END TAB:tab_supp_q_p2
\bottomrule
\end{tabular}
\end{table}

\section{Including commercial driverless service}\label{sec-appendix-commercial}

The analysis uses AV crashes and mileage from autonomous testing only (main text, Section~\ref{main:sec-data-sources}). Commercial driverless service has grown quickly in San Francisco since 2023 and now accounts for most of the autonomous miles driven in the city. This section describes the public data that could add it to the model, an exploratory run with these data, and the difficulties that led us to keep the testing data in the main analysis.

\subsection{Available data}\label{sec-appendix-commercial-data}

Until April 2026, holders of a deployment permit did not report their collisions or mileage to the California DMV \citep{CADMVAVIM2026}. Three other public sources cover commercial service, each in part.
\begin{itemize}
\item The NHTSA Standing General Order (SGO) \citep{NHTSASGO} lists the crashes of all operators, with the city but without the street location, and without mileage.
\item The California Public Utilities Commission (CPUC) \citep{CPUCAV} publishes quarterly reports of the passenger-service operators: monthly fleet mileage, trip starts and ends by census tract, and collisions counted by census tract and quarter. The trip-level and incident-level files are fully redacted, and so are the tract-level files of 2025.
\item The Waymo Safety Impact Data Hub \citep{WaymoHub} lists every SGO crash of Waymo's rider-only vehicles (without anyone in the driver's seat) with its date and a short description of its location, such as ``X Street at Y Street''. It also gives the cumulative rider-only mileage since September 2020 in cells of about one square kilometer, in successive releases.
\end{itemize}
For the operators that offered commercial service in San Francisco, these sources give crash locations and zone-level mileage only for Waymo, from the Data Hub, and tract-level crashes with city-level mileage for Cruise, whose driverless service ran from 2022 to October 2023, from the CPUC reports.

\subsection{Exploratory combined data set}\label{sec-appendix-commercial-build}

We built an AV crash file and a mileage series that cover all autonomous driving in San Francisco from three streams. (i) Testing other than Waymo's driverless testing: the DMV collision reports and the DMV testing mileage of Section~\ref{main:sec-data-sources} of the main text. (ii) Waymo rider-only driving, testing and commercial service together: crashes from the Data Hub, located by matching the location descriptions to the intersections of the OpenStreetMap road network, and mileage from the Data Hub cells, overlaid on the superzones. (iii) Cruise driverless service: CPUC collisions, placed in the census tract where they were reported, and CPUC mileage. \Cref{tab:commercial-data} gives the result. The series are grouped by calendar year, but the 2025 Waymo crashes and miles stop on 15 June while the other streams extend further into 2025. Consequently, the 2025 combined total is not a full-year estimate under a common observation window (see \Cref{sec-appendix-commercial-challenges}).

\begin{table}[H]
\centering
\caption{Combined AV data, all autonomous driving in San Francisco (exploratory, not used in the main analysis). Crashes in autonomous mode inside the 65 superzones and mileage $N_A(t)$ (million miles), by stream. ``Testing'' excludes Waymo's driverless testing, which is part of ``Waymo rider-only''. Waymo data stop on 15 June 2025, while other 2025 streams cover longer periods. All series are by calendar year, so the testing mileage differs from $N_A(t)$ of the main text, which uses December--November reporting years and includes Waymo's driverless testing. The last column gives crashes per million reported miles of the assembled streams; the 2025 value is not a comparable annual rate.}
\label{tab:commercial-data}
\begin{tabular}{lrrrrrrrr}
\toprule
 & \multicolumn{3}{c}{AV crashes} & \multicolumn{3}{c}{$N_A(t)$} & & \\
\cmidrule(lr){2-4}\cmidrule(lr){5-7}
Year & Testing & Waymo & Cruise & Testing & Waymo & Cruise & Total $N_A(t)$ & Rate \\
\midrule
2021 & $46$ & $0$ & $0$ & $3.62$ & $0.00$ & $0.00$ & $3.62$ & $12.7$ \\
2022 & $79$ & $1$ & $2$ & $4.83$ & $0.06$ & $0.05$ & $4.94$ & $16.6$ \\
2023 & $48$ & $39$ & $23$ & $5.59$ & $2.28$ & $0.37$ & $8.24$ & $13.4$ \\
2024 & $16$ & $198$ & $0$ & $2.55$ & $12.94$ & $0.00$ & $15.50$ & $13.8$ \\
2025 & $28$ & $172$ & $0$ & $2.06$ & $11.81$ & $0.00$ & $13.87$ & $14.4$ \\
\bottomrule
\end{tabular}
\end{table}

With these data, the number of AV crashes grows from $46$ to more than $200$ a year, and the descriptive ratio of recorded crashes to assembled million miles ranges from $12.7$ to $16.6$, although the 2025 mixed observation periods limit direct annual comparison. We fitted the model of the main text to them with the settings of the main analysis. In the 2025 temporal holdout, the predictions are close to the observations ($206$ predicted crashes against $200$ observed, $R^2=0.70$ against $0.60$ for the intercept-only model). In 2024, the model places the crashes poorly ($R^2=0.17$ against $0.47$), and in the west-to-east holdout it predicts $149$ crashes against $88$ observed. The training years 2021--2023 are mostly testing, whose spatial footprint differs from that of the 2024 commercial service. Allocating Waymo's miles across zones using the Data Hub cells, instead of using a single city-wide $N_A(t)$, improves this setting ($R^2=0.48$ against $0.54$ for the intercept-only model, and $114$ predicted crashes against $88$ in the west-to-east holdout), but the selected covariates then add little to the zone-level mileage.

\subsection{Difficulties}\label{sec-appendix-commercial-challenges}

\paragraph{Crash locations.} The Data Hub gives a text description, not coordinates. Of the $757$ Waymo crashes in San Francisco (September 2020 to June 2026), $704$ ($93\%$) could be placed at an intersection; the others are described by a house number, a block, a parking lot or a freeway ramp, or name streets that do not meet in our road network. The CPUC collisions of Cruise are known only by census tract and quarter, and some of the tract codes follow the 2020 census and others the 2010 census.

\paragraph{Testing and commercial service overlap.} The Data Hub does not separate Waymo's driverless testing from its commercial service, while the DMV files contain the testing part. Of the $59$ Waymo driverless crashes in the DMV collision reports, $57$ match a Data Hub crash on the same day at the same place; they must be counted once. In the same way, Waymo's DMV driverless testing miles are part of its Data Hub mileage.

\paragraph{Timing of the mileage.} The Data Hub mileage is cumulative, and the releases we could obtain end in September 2024, March 2025, December 2025 and June 2026. Annual mileage requires splitting the increments between these dates, which we did in proportion to the monthly mileage of the CPUC and DMV reports. Before September 2024, the only snapshot is the cumulative total since 2020, so the spatial distribution of Waymo's miles cannot be followed from year to year, and the annual totals rely entirely on the monthly reports (whose San Francisco total exceeds the Data Hub total by $14\%$ up to September 2024). The DMV mileage of the main analysis is also counted over December--November reporting years, which differ from the calendar years of the other sources.

\paragraph{Change in crash reporting in 2025.} From 16 June 2025, the third amendment of the SGO no longer requires the report of crashes with less than \$1{,}000 of property damage and no injury, unless the AV struck another vehicle or object or the crash involved a single vehicle \citep{NHTSASGO,WaymoHub}. Waymo's number of reported crashes per million miles in San Francisco falls accordingly, from $11.8$ to $18.3$ per quarter between the fourth quarter of 2023 and the second quarter of 2025 to $7.6$ and $8.0$ in the last two quarters of 2025. Crash counts before and after the change are therefore not comparable, and the DMV collision reports of testing are not affected. Keeping a consistent definition requires either stopping the data in June 2025, as in \Cref{tab:commercial-data}, or restricting all crashes to those reported under both rules (police-reported or injury crashes), which leaves too few AV crashes per zone.

\paragraph{Where the fleets drive.} Commercial service is concentrated in parts of the city, and its footprint changed as the service area grew. A single city-wide $N_A(t)$, as in the main analysis, assumes that AV and HV miles are distributed alike across zones, which fits commercial service poorly (\Cref{sec-appendix-commercial-build}). Zone-level AV mileage exists only for Waymo and only from the Data Hub cells. HV mileage by zone is not available to us, so a zone-level model must approximate it, for instance by the distribution of HV crashes.

\paragraph{Crash definitions.} As in the main analysis, the AV records contain every collision reported by the operators, whereas the HV records contain only police-reported injury crashes (main text, Section~\ref{main:sec-data-sources}). Adding commercial service does not change this. The Data Hub flags crashes with a speed change below 1~mph, but the DMV reports have no such flag, so removing low-speed contacts from Waymo's crashes alone would make the streams inconsistent.

\paragraph{Other operators.} Cruise's commercial crashes are located only by tract, and no public source gives the zone-level mileage of the testing fleets. The new DMV reporting rules of April 2026 \citep{CADMVAVIM2026} require deployment-permit holders to report collisions and mileage, which should provide consistent data for all operators from 2026.

\paragraph{Data that would help.} In decreasing order of importance: HV mileage by zone (for instance from a regional travel model); AV mileage by zone and year for all operators, including earlier Data Hub releases; the DMV deployment reports from 2026 onward, with the corresponding HV data; a complete street-centerline file to locate the remaining crashes; and covariates that vary over time, such as the boundaries of the commercial service area and recent ride-hailing demand.

\end{document}